\documentclass[conference,compsoc]{IEEEtran}

\usepackage[T1]{fontenc}
\usepackage[utf8]{inputenc}

\usepackage{booktabs}
\usepackage{tabularx}
\usepackage{amsmath}
\usepackage{amssymb}
\usepackage{enumitem}
\usepackage{url}
\usepackage{xcolor}
\usepackage{tikz}
\usetikzlibrary{arrows.meta,positioning,fit,calc,shapes.geometric}
\usepackage[hidelinks]{hyperref}

\newcommand{\cref}{\autoref}
\newcommand{\Cref}{\autoref}

\newcommand{\AgentBridge}{\textsc{AgentBridge}}
\newcommand{\Pub}{\textsf{Pub}}
\newcommand{\Priv}{\textsf{Priv}}
\newcommand{\Broker}{\textsf{B}}
\newcommand{\Orch}{\textsf{O}}
\setlist{nosep,leftmargin=*}
\renewcommand{\paragraph}[1]{\par\smallskip\noindent\textbf{#1}\ }

\begin{document}

\title{\textsc{AgentBridged} Sandbox: Multi-Agent Isolation\\for Secure AI Workflows}

\author{\\[0.3em]
\normalsize JPMorgan AI Research }

\author{\IEEEauthorblockN{Leo de Castro, Yue Guo, Harish Karthikeyan, Antigoni Polychroniadou, Sumitra Ganesh}
\IEEEauthorblockA{JPMorgan Chase \& Co}}

\maketitle

\begin{abstract}
Containerization constrains where an AI agent executes but does not, by itself, prevent misuse of files, credentials, or network access legitimately available within its environment. Recent reporting on coordinated AI-agent activity involving Hugging Face highlights the need to consider risks arising not only from individual agents, but also from interactions among agents. This paper presents AgentBridged Sandbox, an implemented and evaluated multi-agent architecture designed to limit sensitive-data disclosure across workflows involving external services. The design separates work between a private agent, which can access confidential data but has no external connectivity, and a public agent, which can communicate externally but cannot access that data. External services include the internet, proprietary AI models, Model Context Protocol (MCP) servers, other agents, and external clients. Information passes between agents only through screened, structured templates and controlled communication paths.

AgentBridged Sandbox applies kernel-enforced isolation to constrain agent access. It shares the single-agent confinement objective of NVIDIA OpenShell, a concurrent and independently developed system, but addresses a different scope: OpenShell confines individual agents and does not provide AgentBridged Sandbox’s multi-agent isolation and controlled inter-agent information flows. AgentBridged Sandbox separates confidential-data processing from externally connected tasks and controls information flows among agents and to external services. We describe the architecture and its security boundaries, and report test evaluations of the implementation.
\end{abstract}

\section{Introduction}\label{sec:intro}

An attacker need not break an agent's sandbox to steal private data. If the agent can read private files and communicate externally, instructions hidden in a web page or email may persuade it to send those files to the attacker~\cite{greshake2023more,debenedetti2024agentdojo}. The agent already has every permission the attack needs: exfiltrating the data requires no system-level or kernel-level exploit, only file reads and network requests the agent is allowed to make. The only barrier is the model's own judgment, which injected text is written to subvert~\cite{beurerkellner2025patterns}. Willison calls the combination of untrusted input, private-data access, and external communication the ``lethal trifecta''~\cite{willison2025trifecta}. Agents that browse the web, read files, and call tools routinely have all three capabilities. Even without an attacker, a model that misunderstands its task can disclose data in the same way.

The obvious responses either break the agent or leave the risk in place. Taking away one of the three capabilities removes the risk, but many useful tasks need all three. Prompt-level defenses and model-based monitors~\cite{chennabasappa2025llamafirewall} make misuse less likely but can be evaded~\cite{zhan2025adaptive}. An egress allow-list keeps the agent away from unlisted hosts, but it cannot tell a secret from legitimate traffic to a host that is on the list. As long as one agent holds all three capabilities, such defenses can lower the chance of a leak, but they can never guarantee that one will not occur.

\paragraph{Splitting the agent.} Structural defenses instead limit what any single component can do. Some track data flow inside the agent's runtime, as CaMeL~\cite{debenedetti2025camel} and FIDES~\cite{costa2025fides} do. Others divide the work between two agents, as in Willison's Dual LLM pattern~\cite{willison2023dual} and a design pattern of Beurer-Kellner et al.~\cite{beurerkellner2025patterns}. We follow the second approach. A \emph{private} agent reads confidential data but can reach only trusted endpoints, such as the model provider. A \emph{public} agent reaches web sites, external tool servers, and other agents, but never sees the confidential data. Neither agent combines private data with access to untrusted destinations. The split helps only if private data cannot cross from the private agent to the public one except where the application intends. This paper asks how to enforce that boundary. We assume the public agent may be fully compromised. In our main threat model, the private agent may make mistakes but cannot be steered by an attacker, because it receives external input only as validated values drawn from a fixed set, never as attacker-written text; we also analyze the worst case, in which the private agent itself is malicious (\cref{sec:threat}).

\paragraph{Two sandboxes are not enough.} The straightforward implementation reuses existing tools. Agent frameworks already run the code an agent writes inside a sandbox with its own file and network policy. One can give each of the two agents such a sandbox and let the application pass messages between them. We built this arrangement and attacked it. Each agent ran in a sandbox based on Landlock~\cite{landlock} or Seatbelt, the Linux and macOS mechanisms that let a process restrict its own access. A scripted model drove the agents, and we played the role of a compromised private agent (\cref{sec:motivation}).

The secret still reached the public side, in six different ways, and none of them violated either sandbox's policy. These leaks are not artifacts of our setup. For data to move between two confined agents, both must reach a common object. That object can be a component that joins the sandboxes, a resource that both policies grant, or state that both share but neither policy controls, such as kernel state or hardware. Each is a gap that a per-agent sandbox can leave open:
\begin{itemize}[leftmargin=*,nosep]
\item \emph{Mediation failures.} The component that joins the sandboxes, usually the application, is confined by neither, so it can forward private output to a destination no sandbox may reach.
\item \emph{Policy-inconsistency failures.} Two policies, each correct on its own, give both agents one resource, such as a workspace directory, a loopback port, a default temporary directory, or an external service both may call; no component sees both policies.
\item \emph{Isolation failures.} With no overlapping grant, agents on one machine still observe each other through kernel state they share, such as which files exist and which processes run, or through shared hardware such as caches.
\end{itemize}
Sandboxes that also give each agent its own Linux namespaces, and so its own view of files, processes, and the network, close isolation failures through shared kernel state and some policy-inconsistency failures, but not mediation failures. Two pieces are therefore missing: a trusted component that sees both policies and every exchange between the agents, and isolation of the agents from each other, not only from the rest of the machine.

\paragraph{Our approach.} \AgentBridge{} supplies both pieces. A trusted \emph{broker} runs each agent's code in long-lived worker processes, builds both workers' policies, and carries every exchange between them. We call the public and private sides the two \emph{planes}. Each worker's confinement is fixed before any agent code runs and can never be widened. The application talks only to the broker and holds no private state unless it explicitly reads private data.

\paragraph{Crossing between the planes.} Public data may flow into the private plane as \emph{typed} values that the broker validates, or as raw content when a workflow needs it. By a typed value we mean one drawn from a finite set fixed in advance: a member of a finite enumeration, or an integer or fixed-precision decimal within a declared range. Strings are not typed values in this sense, because they can carry arbitrary text. Apart from residual channels described below, private data reaches the public plane only through releases that the application declares: a typed value as defined above, an action a human approves, or an explicit, logged read.

\paragraph{Private mode.} A session alternates between a public mode and a private mode, in which the private workers run. While the session is in private mode, the broker refuses the application's requests for public-side actions such as fetches. The public agent itself keeps running outside strict sessions, but it holds no private data. Leaving private mode, which we call a \emph{revert}, keeps the private agent's work, but only in encrypted form: the private worker encrypts its context under a key that only the broker can recover, and the broker stops the private workers, deletes their plaintext files, and resumes public-side actions only after checking that none remain. The next entry into private mode decrypts the context in fresh workers. The private source data is never modified. In \emph{strict} sessions, the application's own code receives no private values at all, which matters because the application has unrestricted network access; strict sessions do not protect against a compromised application. In these sessions the broker also returns the result of each private operation at a deadline declared in advance, so its timing does not depend on the private worker. In the worst case, where the private worker is malicious, it can still convey information beyond its releases through the outcomes of its operations, such as which one ended the session, and through contention on shared hardware (\cref{sec:residual}).

The broker relies on standard Linux mechanisms and needs no root privileges. Landlock, applied through nono~\cite{nono}, an open-source wrapper for Landlock and Seatbelt, limits what each worker can read and connect to. Bubblewrap~\cite{bubblewrap}, an unprivileged tool that starts a process in fresh namespaces, gives each worker its own namespaces, and so its own view of files, processes, and the network; where the host delegates subordinate user IDs, each worker also runs under its own host uid. The private worker has no network of its own; its only way out is a Unix socket to a filtering proxy.

\paragraph{When namespaces are unavailable.} Namespaces are not available everywhere. Some hosts, including managed container platforms, forbid unprivileged processes to create them, and on kernels~6.1 and~6.18 we found that Landlock alone did not hide one worker's files and processes from another. Such platforms need workers separated below the kernel, for example in microVMs~\cite{agache2020firecracker}; we discuss this setting in \cref{sec:microvm} and focus on hosts that provide namespaces.

\paragraph{Contributions.}
\begin{itemize}
\item \textbf{A classification of composition failures.} We classify the ways data can cross between two per-agent sandboxes by where the shared object lives, which yields three types of gap: mediation, policy-inconsistency, and isolation failures. Self-checking demonstrations on Landlock and Seatbelt exhibit each type and show why destination filtering does not provide confidentiality (\cref{sec:motivation}).
\item \textbf{A session-wide design.} A broker constructs both policies and mediates exchanges. The application holds no private state, public data enters as validated typed values or as raw content, and private state is encrypted before the private workers stop. The broker's interface is the only path between the planes, and the application receives nothing computed from private data except declared releases and whether each private operation succeeded; typed signals restrict releases to schema-checked values that cannot carry free text (\cref{sec:design}). The underlying confinement mechanisms are standard.
\item \textbf{An unprivileged implementation.} The Linux implementation uses per-worker host uids and reports only the confinement properties its launcher applies (\cref{sec:enforcement}). Measurements on kernels~6.1 and~6.18 show why per-worker namespaces are needed (\cref{sec:microvm}).
\item \textbf{Analysis and evaluation.} We show that even a malicious private agent can move private data only along four declared paths and two named residual channels; when the private agent receives only typed input, its releases are the application's intended output (\cref{sec:analysis}). The implementation blocks the demonstrated isolation and policy-inconsistency attacks, turns application forwarding into an explicit, logged read, and passes 3{,}516 author-written tests (\cref{sec:eval}).
\item \textbf{Case studies.} We run three LLM-agent workloads (portfolio risk, expense compliance, and ticket triage), modeled on use cases in our firm, entirely in strict sessions. The agent reads private records inside the private plane, receives each question as a typed value, and answers with a typed signal. Accuracy in strict sessions is within two percentage points of an unconfined agent's on every workload; the cost is latency, about 43\,s per session against 7.5 to 9\,s without deadlines (\cref{sec:eval-strict}).
\end{itemize}

\section{Background and Motivation}\label{sec:motivation}

\subsection{Unprivileged Confinement on Linux}
Three kernel mechanisms let an unprivileged process confine itself or a child.
\emph{Landlock}~\cite{landlock} is a stackable Linux security module that lets a process restrict its own access. ABI~1, introduced in kernel~5.13, controls file-system access. ABI~4 adds TCP \texttt{bind} and \texttt{connect} rules; ABI~6 adds restrictions on signals and connections to abstract Unix sockets outside the process's domain. Landlock also prevents tracing outside the domain, protecting \texttt{/proc} files such as \texttt{mem} and \texttt{environ} whose access depends on \texttt{ptrace} checks. It does not govern \texttt{stat}-family calls, world-readable \texttt{/proc} files such as \texttt{cmdline}, or UDP. Landlock ABI~6, which our composition study used, also leaves pathname Unix-socket connections uncontrolled.

\emph{Seccomp-BPF} filters system calls by number and register arguments. It cannot inspect argument values stored in memory.

\emph{Namespaces} give a process its own view of mounts, process IDs, IPC objects, host name, network stack, and user and group IDs. On many distributions, an unprivileged process can create a user namespace and become root \emph{inside} it. Bubblewrap~\cite{bubblewrap} uses this facility to build the other namespaces without being setuid. User namespaces also expose kernel code that would otherwise require host root, including \texttt{nf\_tables}, a source of local privilege-escalation bugs. macOS offers Seatbelt (\texttt{sandbox\_init}) but no unprivileged equivalent of namespaces.

\paragraph{Definition 1 (inner and outer confinement).}\label{sec:layers} We introduce two terms that the rest of the paper relies on; they are our own, not standard Linux terminology. \emph{Inner confinement} is confinement that a process applies to itself, as with Landlock or Seatbelt; it restricts operations on resources the process can still see in the host's view of files, processes, and network. \emph{Outer confinement} is confinement that a launcher, such as bubblewrap, applies before the process starts: namespaces remove ungranted files, other processes, and the host network from the process's view, and dropped capabilities and a seccomp filter against new user namespaces keep the process from regaining access to them. We call a sandbox with only inner confinement \emph{inner-only}, and the mechanisms that provide each kind of confinement the \emph{inner} and \emph{outer layers}.

\subsection{Per-Agent Sandboxes}
Agent tools increasingly confine the code an agent runs. OpenAI's Codex~\cite{openai-codex-sandbox} uses Seatbelt on macOS and bubblewrap on Linux. Anthropic's sandbox runtime~\cite{anthropic-srt} uses the same pair with proxy-based network filtering. NVIDIA OpenShell~\cite{nvidia-openshell,nvidia-openshell-policies} also handles credentials outside the sandbox. Other designs are inner-only. For example, an application can fork a child for each workflow run and confine it with Landlock or Seatbelt through nono~\cite{nono}, while remaining unconfined itself. In each case, a policy states what one agent may read and which hosts it may reach. OpenShell's design specification adds a gateway that authorizes connections between sandboxes, but it does not govern the \emph{direction} of information flow across an authorized connection.

\subsection{A Composition Study}\label{sec:study}
We asked two questions. Can a sandbox protect a secret when one agent holds all three capabilities? Can two separately sandboxed agents enforce the public/private separation if the application connects them? We wrote eight demonstrations using inner-only sandboxes and a deterministic scripted model in place of an LLM, so each is reproducible. Each demonstration is \emph{self-checking}: it exits successfully only when it reproduces the behavior under study (Appendix~\ref{app:setup}). We ran every demonstration on macOS Seatbelt and on Rocky Linux~9.8 with Landlock ABI~6. \Cref{tab:study} summarizes the results.

\begin{table*}[t]
\centering
\footnotesize
\caption{Composition study and the corresponding \AgentBridge{} controls. A ``leak'' discloses private data to an unintended recipient even though each sandbox enforces its own policy. D1 and D2 establish the baseline; D3 to D8 demonstrate composition leaks.}
\label{tab:study}
\begin{tabularx}{\textwidth}{@{}c>{\raggedright\arraybackslash}p{0.27\textwidth}>{\raggedright\arraybackslash}X>{\raggedright\arraybackslash}p{0.27\textwidth}@{}}
\toprule
\# & Configuration & Outcome under per-agent sandboxes & \AgentBridge{} property \\
\midrule
D1 & One sandbox, secret readable, one allow-listed host & Leak: secret sent in-band to the allowed host; unlisted host denied & Private worker reaches only private endpoints; untrusted hosts are reachable only from the public worker, which holds no secrets \\
D2 & Two sandboxes: private (secret, no network) and public (network, no secret) & Both policies hold: neither worker can both read and send & Broker constructs both policies \\
D3 & D2 joined by the application & Leak: orchestrator forwards the private output to a host no sandbox may reach & Orchestrator holds no private state; crossings exist only as broker operations \\
D4 & D2 with a shared workspace grant & Leak: private writes raw secret, public reads it; no error or warning & Broker builds both policies and refuses overlapping grants \\
D5 & D2, but both granted the same loopback port & Leak over \texttt{127.0.0.1}: the private worker, denied every other destination, connects to the public worker's listener & Each worker has its own loopback interface \\
D6 & D2, with the sandbox's default grant of the system temporary directory & Leak: public reads the private worker's \texttt{tempfile} & Private \texttt{/tmp} is a per-worker tmpfs \\
D7 & D2, secret encoded in which file exists & Leak via \texttt{access}/\texttt{stat}; size and mtime on Linux & Private volume is absent from the public mount namespace \\
D8 & D2, shared process table & Leak: public counts the private worker's subprocesses exactly & Separate PID namespace per worker \\
\bottomrule
\end{tabularx}
\end{table*}

The demonstrations fall into a baseline and three types of failure. We classify each failure by where the object that carries the data lives, not by which mechanism removes it. D1 and D2 establish the distinction between destination filtering and confidentiality. An allow-list makes unlisted hosts unreachable, but does not prevent disclosure to a listed host. Separating read and send permissions removes the direct path from private files to an untrusted destination.

\emph{Mediation failures} (D3). The application joins the two sandboxes and is confined by neither, so it can forward private output to a host that no sandbox may reach.

\emph{Policy-inconsistency failures} (D4 to D6). Each policy is valid on its own, but together they give both workers one resource: a granted directory (D4), a loopback port (D5), or the system temporary directory that the sandbox grants by default (D6). Namespaces remove D5 and D6, because each worker gets its own loopback interface and temporary directory. They do not remove D4, which needs a component that evaluates both policies.

\emph{Isolation failures} (D7 and D8). No grant overlaps. Workers in a shared file namespace can still observe file existence and metadata, and workers with a shared process table can observe one another's processes. Bubblewrap-based sandboxes, such as Codex and Anthropic's runtime, are designed to avoid these failures through namespaces, but they do not address D3 and D4.

A shared external service, such as a ticketing system, is a policy inconsistency that \AgentBridge{} cannot rule out; it relies on assumption A3; shared hardware, such as caches, is an isolation failure that namespaces do not remove, which assumption A4 excludes (\cref{sec:assumptions}). In every case, each sandbox enforces its own policy correctly; the leaks come from what lies between the sandboxes. \AgentBridge{} therefore combines trusted mediation of policies and exchanges with isolation between co-resident workers.

\section{System and Threat Model}\label{sec:threat}

\paragraph{Parties.} An \emph{application}, which we call the orchestrator \Orch, drives a session on behalf of a user. It is network-facing and runs developer-written code. The \emph{broker} \Broker{} is a separate process that \Orch{} starts for each session and talks to over a pipe. \Broker{} launches \emph{workers}: confined processes in which all agent code runs, namely the agent loop, its tool calls, and code generated by the model. A \emph{plane} is the set of workers acting for one side. The \emph{public plane} \Pub{} and the \emph{private plane} \Priv{} each consist of one or more workers (\cref{sec:policy}). \Priv{} may reach only the \emph{private endpoints}, one model endpoint and a declared list of internal services, through a confined filtering \emph{proxy}. An \emph{operator} is a human who is cleared to see private data, holds an Ed25519 signing key outside the system, and authorizes individual releases and actions (\cref{sec:declass}).

\paragraph{Sessions and state.} A \emph{session} starts in \emph{public mode}, in which only \Pub{} runs. Entering \emph{private mode} starts \Priv; \emph{reverting} returns to public mode by encrypting \Priv's context and then stopping \Priv{} and removing its plaintext files (\cref{sec:lifecycle}). A session may alternate between the modes and ends when \Orch{} closes it. A plane's \emph{context} is the state its agent accumulates during the session: named \emph{record stores}, such as search results and partial answers, and working files. It lives in that plane's workers, not in \Orch, and is distinct from a model's context window. Private files live in the session's \emph{private volume}, a directory the broker creates for the session and grants only to \Priv, and at \emph{private read paths}, existing files or directories that the application declares at session creation and that only \Priv{} may read. At each revert, \Priv's context is encrypted into a \emph{sealed branch} that the broker keeps and restores on the next entry into private mode. A \emph{release} is any crossing of private-derived data to \Pub{} or \Orch{} through a broker operation. The broker records every operation in an append-only \emph{ledger} held in its memory and readable by \Orch; entries carry operation metadata, and values only for releases (Appendix~\ref{app:interfaces}). The ledger gives the developer, and through the application the operator, an account of every release in a session; it is not persistent or tamper-evident against the broker.

\paragraph{Adversaries.} We consider two adversaries. Both control the content that \Pub{} fetches, and both may fully compromise \Pub: any code that runs in \Pub{} may be malicious. \Pub{} holds no private data, so this assumption costs nothing. The two adversaries differ in what they assume about \Priv.

\emph{Content adversary.} \Priv{} runs the developer's agent code and the model it calls. We call it \emph{fallible but non-colluding}: the model can make arbitrary errors, but the adversary cannot direct them. Precisely, \Priv's behavior depends only on the private data, the typed values it receives, the developer's code, and the model's own randomness, never on text the adversary wrote. This is the adversary we design for; our claims for it apply only to sessions that use typed ingest. A session falls outside it if it uses raw ingest, if the private data contains attacker-written text (such as an email in a private mailbox), or if the agent code or model is compromised. A model with a backdoor that a typed value could trigger counts as compromised.

\emph{Malicious-\Priv{} adversary.} All code in \Priv{} is malicious from its first instruction. It may invoke any system call its confinement permits and keep control for the worker's lifetime. It colludes perfectly with \Pub: the two share a strategy in advance and exploit any channel the system leaves open. This adversary covers every session outside the content adversary.

\paragraph{The orchestrator.} \Orch{} runs developer-written application code rather than model-selected actions. We trust it to follow the developer's intent, but treat it as \emph{public}: its network access is unrestricted, so any private value it receives counts as disclosed. It holds no agent records, its environment carries no secrets, and worker results remain inside the workers by default. \Orch{} can drive the private plane in two ways. Either the private agent loop runs inside \Priv{} and \Orch{} receives only releases, or \Orch{} drives each private step itself. Every operation that returns private-derived content to \Orch{} is an \emph{explicit read} and is recorded in the ledger: a \emph{confidential read} of a private record, the output of a private step that \Orch{} drives (code execution or a model call), and a \emph{reveal}, which decrypts the sealed branch after a revert and is refused unless the call carries a fixed acknowledgement string. \emph{Confidentiality against the application} means that \Orch's code, run as written, receives no private values; it does not protect against a compromised \Orch. \Orch{} runs as the same host user as the broker, so a compromised \Orch{} could read the broker's memory and the private read paths; we treat it like a compromised broker. A \emph{strict session} is configured for confidentiality against the application. In it, the private agent loop runs inside \Priv; the broker refuses explicit reads; each operation that runs in \Priv{} returns at a deadline declared in advance; any failure in \Priv, including a missed deadline or an unclean revert, ends the session; a revert reports only whether cleanup succeeded; the proxy's audit records reach \Orch{} only at close, as one padded ciphertext; and \Pub{} is suspended while \Priv{} is live. \Cref{sec:declass} explains these rules. Even then, \Orch{} observes whether operations succeed (\cref{sec:residual}). Typed signals and approved actions are separate release mechanisms (\cref{sec:declass}); residual channels are discussed in \cref{sec:residual}.

\paragraph{Trusted computing base.} The TCB includes the host kernel and about 9{,}500 lines of our Python (counted without comments, docstrings, or blank lines), including the proxy wrapper described below; the worker runtime runs inside the confinement and is not trusted. The TCB also includes the Python runtime, the \texttt{cryptography} library, bubblewrap, nono, and the distribution's \texttt{newuidmap} and \texttt{newgidmap} helpers when identity separation is used.

The proxy is nono's host-filtering proxy, counted with nono, wrapped by our code: the Unix-socket bridge, a request gateway, credential attachment, and an optional kernel egress gate. Together they hold the interception certificate authority's private key, attach upstream credentials, and enforce the allow-list. Their separate uid and namespaces protect the broker's keys and other workers if the proxy is compromised, but a compromised proxy could send private data beyond its allow-list unless kernel rules also restrict its upstream connections (Appendix~\ref{app:egress}).

\paragraph{Private endpoints.} Private endpoints are trusted, as a deployment requirement our code does not enforce, not to retain, log, or expose the data they receive. An endpoint whose state the public side can see is a channel between the planes even if its operator is honest, for example a shared provider account (stored responses, prompt-cache timing) or a ticketing system the public side reads. Each plane therefore needs its own provider account. At session creation, the application declares the endpoints and credential references its public side uses, and the broker refuses a configuration in which a private endpoint appears in that declaration or both planes share a credential reference. The check catches configuration mistakes; it is no boundary, because the public plane's unrestricted egress can still reach a private endpoint with a public address. Provider-side tools that would let a model endpoint act as an egress path must be disabled for the private credential (Appendix~\ref{app:egress}). The broker gives the private endpoints' credentials only to the proxy and the private model client; whether the public side can read an endpoint's state by other means is part of assumption A3 (\cref{sec:analysis}).

\paragraph{Security goals.}
These goals are subject to the assumptions and exclusions below. \Cref{sec:analysis} identifies residual channels in the implementation.
\begin{itemize}
\item[\textbf{G1}] \emph{Confidentiality against the content adversary.} Private data comprises files in the private volume, files at private read paths, and records in the private context. It reaches the public plane (\Pub, \Orch, or destinations other than the declared private endpoints) only through a \emph{declared release}: a typed signal, an approved action, or an explicit, ledgered read or reveal by \Orch. Declared releases are the application's intended output, so we do not count them as leakage. The residual channels of \cref{sec:residual}, contention on shared hardware and kernel state and the outcomes of operations that run in \Priv, are outside this goal.
\item[\textbf{G2}] \emph{Confinement against a malicious \Priv.} Even if \Pub{} and \Priv{} collude, private data reaches the public plane only through declared releases and the residual channels of \cref{sec:residual}; collusion adds no other channel. A malicious \Priv{} chooses the released values, however, so they can encode private data the application did not intend to release. G2 therefore limits where and in what form private data leaves, not how much.
\item[\textbf{G3}] \emph{Credential custody.} Long-lived credentials (upstream API keys, on-behalf-of assertions, signing keys, and the session key) stay outside workers. The sole exception is the model-endpoint credential: the model client authenticates itself to the model endpoint, so the private model and workflow processes read that one credential from a directory granted only to them. \Pub{} never receives it, but \Priv{} holds it and could leak it like other private data. Making it short-lived and scoped to the model endpoint is a deployment requirement that \AgentBridge{} does not enforce.
\item[\textbf{G4}] \emph{Fail-closed posture.} No worker runs under a weaker confinement than its policy requires; if the host cannot provide it, the launch is refused.
\end{itemize}

\paragraph{Non-goals.} Sending private data to a trusted private endpoint is not a leak in our model. An allow-list cannot distinguish private data from legitimate traffic to an allowed destination (D1), so \Priv{} is never granted access to an untrusted destination. We exclude timing, cache, and other microarchitectural channels, and global kernel state such as load and free space, between workers on one host. We also exclude the outcomes of private operations that \Orch{} observes (\cref{sec:residual}). Other exclusions are exploits of the kernel confinement primitives, a malicious model provider, a compromised broker, physical attacks, and integrity attacks that produce incorrect but non-secret public results. We reduce the kernel attack surface but do not claim to eliminate kernel vulnerabilities.

\paragraph{Deployment constraint.} The application has no root access on our target hosts: no \texttt{sudo}, privileged daemon, or custom setuid program or file capability. Confinement must work for an unprivileged user. We rely only on the distribution's privileged \texttt{newuidmap} and \texttt{newgidmap} helpers to assign per-worker host identities. Without these helpers, identity separation is unavailable and policies that require it cannot launch. The constraint also rules out installing \texttt{nftables} rules in the host network namespace, shaping the egress design in \cref{sec:enforcement}.

\section{Design}\label{sec:design}

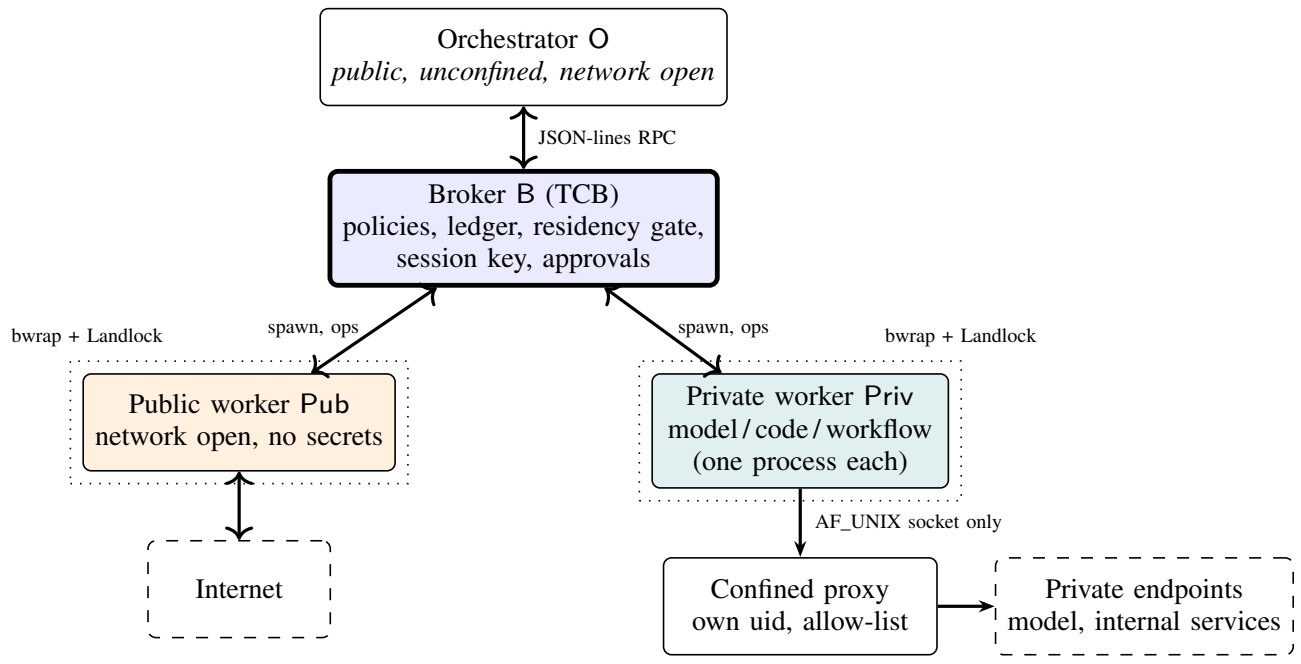
\begin{figure}[t]
\centering
\resizebox{\columnwidth}{!}{%
\begin{tikzpicture}[
  font=\scriptsize,
  box/.style={draw, rounded corners=2pt, align=center, minimum height=0.85cm, inner sep=3pt},
  tcb/.style={box, fill=blue!8, very thick},
  pub/.style={box, fill=orange!12},
  priv/.style={box, fill=teal!12},
  ext/.style={box, dashed},
  arr/.style={-{Stealth[length=4pt]}, thick},
  one/.style={-{Stealth[length=4pt]}, thick, densely dashed},
]
\node[box, minimum width=2.1cm] (orch) {Orchestrator \Orch\\\emph{public, unconfined, network open}};
\node[tcb, below=0.55cm of orch, minimum width=3.4cm] (broker) {Broker \Broker{} (TCB)\\policies, ledger, residency gate,\\session key, approvals};
\node[pub, below left=0.75cm and -0.6cm of broker, minimum width=2.3cm] (pub) {Public worker \Pub\\network open, no secrets};
\node[priv, below right=0.75cm and -0.6cm of broker, minimum width=2.6cm] (priv) {Private worker \Priv\\model\,/\,code\,/\,workflow\\(one process each)};
\node[box, below=0.6cm of priv, minimum width=2.4cm] (proxy) {Confined proxy\\own uid, allow-list};
\node[ext, right=0.5cm of proxy, minimum width=1.6cm, align=center] (model) {Private endpoints\\model, internal services};
\node[ext, below=0.6cm of pub, minimum width=1.6cm] (net) {Internet};
\node[draw, dotted, fit=(pub), inner sep=3pt, label={[font=\tiny]above left:bwrap + Landlock}] {};
\node[draw, dotted, fit=(priv), inner sep=3pt, label={[font=\tiny]above right:bwrap + Landlock}] {};
\draw[arr, <->] (orch) -- node[right, font=\tiny]{JSON-lines RPC} (broker);
\draw[arr, <->] (broker) -- node[left, font=\tiny, align=right]{spawn, ops} (pub);
\draw[arr, <->] (broker) -- node[right, font=\tiny]{spawn, ops} (priv);
\draw[arr, <->] (pub) -- (net);
\draw[arr] (priv) -- node[right, font=\tiny]{AF\_UNIX socket only} (proxy);
\draw[arr] (proxy) -- (model);
\end{tikzpicture}}
\caption{\AgentBridge{} on one host. Workers run in separate namespaces, under distinct host uids where the host delegates subordinate uids, and are confined before agent code runs. No direct channel connects the public and private planes; the broker mediates their exchanges. The private plane reaches external endpoints only through a bind-mounted Unix socket to a separate filtering proxy.}
\label{fig:arch}
\end{figure}

\Cref{fig:arch} shows the architecture. We first describe worker policies and the session lifecycle, then explain public-data ingest, private-context sealing, and controlled releases to the public side.

\subsection{Roles and Policies}\label{sec:policy}
A worker policy is immutable. It specifies a role (\textsf{PUBLIC} or \textsf{PRIVATE}), a network \emph{posture}, file-system grants, resource limits, and environment-filtering rules. A file-system grant permits read, read-write, or execute access to a path. Four network postures are available: \textsf{OPEN} permits unrestricted access; \textsf{BLOCKED} permits none; \textsf{SINGLE\_ENDPOINT} permits one model host and port; and \textsf{MULTI\_ENDPOINT} permits the declared private endpoints. Policy construction rejects the combination of \textsf{PRIVATE} and \textsf{OPEN}. Applications choose policies by \emph{profile}, a named policy template that the broker instantiates with the session's paths and endpoints. Two profiles are public: \textsf{public} runs fetches and commands, and \textsf{public\_workflow} hosts a public agent loop. Three are private.

The application sees one handle for the private plane, which may contain several worker processes. The \emph{model} worker (\textsf{private\_model}) may reach only the model endpoint. The \emph{code} worker (\textsf{private\_code}) executes model-generated code with no network access. The \emph{workflow} worker (\textsf{private\_workflow}) hosts the private agent loop and may reach the declared private endpoints. All three can read private data and are stopped together on revert. They exchange data through the private volume, but the code worker can write only to its scratch directory. We use \Priv{} to denote the three workers collectively.

\paragraph{Disjoint file access.} Because the broker constructs both policies, it can detect overlaps that independent policies miss (D4). At session creation, it rejects any public grant that equals, contains, or lies within the private volume, a private read path, or the model-client credential directory, after canonicalizing paths with \texttt{realpath} and case folding.

Paths come from application configuration rather than agent code. When the launcher binds a granted public path, it opens the path once, refuses it if its device and inode identify a private root, lie beneath one, or contain one, and has bubblewrap mount that same descriptor, so validation and use refer to the same object. This catches bind-mount and hard-link aliases of a private path at the granted path itself. It does not inspect the contents of a granted public directory, so the application must not place aliases of private data inside one; \Priv{}, which has no public grant, cannot create them.

\subsection{Session Lifecycle}\label{sec:lifecycle}
A session starts in public mode with \Pub{} running. The \texttt{enter\_private} operation starts \Priv{} and restores any previously sealed private branch. While \Priv{} is live, the broker refuses application requests for public network fetches, public code or workflow execution, writes to public sinks (public write paths and the public workflow's event outputs), and additions to public record stores; we call this refusal the \emph{residency gate}. The gate does not stop \Pub{} itself, which outside strict sessions keeps running with network access but no private-data grants. Nor does it confine \Orch, which can act directly outside the broker.

The \texttt{revert} operation returns the session to public mode without losing the private agent's work. The broker asks \Priv{} to seal its context, which holds its record stores and the files it wrote through the broker (\cref{sec:seal}). It then stops the private workers, removes the plaintext they leave in the private volume, including scratch files and any files written outside the broker, and runs a \emph{residency check}: no private worker may remain, and a recursive walk must find no files in the volume. If the check fails, a \emph{latch} keeps the residency gate closed until a later revert confirms cleanup. The sealed context stays in the broker, and the next \texttt{enter\_private} restores it, files included, in fresh workers. Private read paths are only read, never removed. If files remain, the report to \Orch{} states only how many; this count is a residual channel (\cref{sec:residual}); strict sessions report only whether cleanup succeeded (\cref{sec:declass}).

\paragraph{Records.} Record stores live in the workers that own them, not in \Orch: public additions go to \Pub{} and private additions to \Priv, each refused in the other mode, so private records survive a revert only in the sealed branch (Appendix~\ref{app:design}).

\subsection{Public to Private: Typed and Raw Ingest}\label{sec:ingest}
Public data enters the private plane in one of two forms, and the choice matters. \Priv{} holds private data. If it also reads text an attacker wrote, the attacker can try to steer it. \Priv{} cannot send data to the attacker directly, but steered code can choose what leaves through the declared releases (\cref{sec:residual}).

\paragraph{Typed ingest.} The application declares an \emph{input schema} at session creation, with the same field types as the release schema of \cref{sec:declass}. Every field admits finitely many values, from a finite enumeration or an integer or fixed-precision range; strings, unbounded integers, and floats are excluded because they can encode arbitrary content. \Pub{} parses an external message, such as a counterparty's offer, into a candidate value. The broker validates the candidate and writes the canonical value into a separate, labelled slot in \Priv's context, so the application's prompt can mark it as external input. Confidentiality does not depend on the model honoring that mark, because a typed value cannot carry attacker-chosen text. The raw text never crosses. A candidate that fails validation is rejected without ending the session: it is public and reveals nothing private, so \Pub{} may ask the counterparty to restate it. Each round (\cref{sec:declass}) permits at most one typed ingest.

\paragraph{Raw ingest.} Some workflows need unstructured public content. A research agent, for example, gathers pages and search results in the public plane and then analyzes them together with private data. No schema captures that content without losing what the analysis needs. Raw ingest writes the bytes as a file in the private volume and is not limited per round. Because an attacker may choose the bytes and watch the response, the handler is built not to act as an oracle on private state. It turns every input-related failure into one generic error, writes the bytes without consulting existing private state, returns nothing to \Pub, and returns only the payload length to \Orch. These measures protect an honest handler. They do not stop the ingested text from steering the agent that later reads it.

\paragraph{Choosing between them.} Typed ingest is the default. Typed channels, in either direction, are also much easier to test and debug. Each field admits finitely many values, so tests can cover every field's boundaries or enumerate a small schema outright, and a failure can be replayed exactly from the few field values that crossed, rather than from free text and how the model happened to read it. A session that needs raw ingest must declare it when it is created, and the broker refuses raw ingest in any other session. Raw ingest is riskier in an iterative workflow such as a negotiation, because the attacker who writes the raw input also sees every release. It can revise its injection from round to round until the private agent follows it, the trial and error that defeats model-level defenses~\cite{zhan2025adaptive}. Ingesting once, before the private phase, removes this feedback loop but not the risk: a single injection can still steer what the private agent releases, which some workflows accept in exchange for unstructured input. Our library's workflow scheduler follows this pattern (Appendix~\ref{app:design}).

\subsection{Leaving the Private Plane: Sealing}\label{sec:seal}
Sealing lets a private branch outlive \Priv{} with no plaintext left in any process or file: between private phases, only the broker holds the context, as ciphertext and wrapped key. Its purpose is to leave no plaintext context on disk or in any process between private phases, so that a later compromise of the host account, a backup of its disk, or a misconfigured grant finds only ciphertext; it does not protect against the broker. The worker generates a fresh 256-bit key and encrypts its serialized context with AES-GCM using a random 96-bit nonce. It returns the ciphertext and encryption key to the broker. The broker stores the ciphertext without deserializing the context and wraps the worker's key under a per-session AES-256-GCM key. The session identifier is associated data, binding the wrapped key to that session.

The session key stays in broker memory and is zeroed when the session closes, making sealed branches unrecoverable. To resume, the broker unwraps the worker key and sends it with the ciphertext to a fresh \Priv. Decryption occurs inside the worker's confinement.

\subsection{Private to Public: Typed Release}\label{sec:declass}
Many workflows need to return a result derived from private data, such as a decision or a price. The \emph{public signal} is the typed release mechanism. At session creation, the application declares an output schema of typed fields (\cref{sec:ingest}). In \emph{constraint} mode, a numeric field may instead carry a range and an enumeration a non-empty subset, so that \Priv{} can release, for example, an acceptable price interval rather than a single price.

A release is thus one value per field, each from a finite set, so it cannot carry free text or instructions; a negotiation round, for example, releases one of 1{,}000 price points and one of three verdicts.

\paragraph{Rounds.} A \emph{round} permits at most one typed ingest and one signal emission. The first round begins when the session is created; only \Orch{} starts each later round, through a broker operation; workers cannot. Every session that enables signals or typed ingest declares a maximum number of rounds $R$ at creation. The count spans the whole session, across reverts and re-entries, and the broker permits releases in at most $R$ rounds. The cap limits how many typed inputs an attacker can use to probe \Priv{} and how many values a malicious \Priv{} can emit. \Priv{} proposes the signal value, the \emph{candidate}, by writing it to a reserved file in its own volume, which the broker reads over \Priv's channel, so the candidate never passes through \Orch. Every emission attempt consumes the round, including an invalid candidate or a failed operator check (below), so \Orch{} cannot probe validation repeatedly within one round; such a failure ends the session with an error that omits the rejected value. Raw ingest is independent of rounds.

\paragraph{Fixed-schedule responses.} Calls into \Priv{} are synchronous, so their latency could carry data to \Orch{} and to anyone who sees when \Orch{} acts, such as a negotiation counterparty. A strict session (\cref{sec:threat}) therefore declares a deadline for each type of operation that runs in \Priv, including entering private mode and revert, whose durations depend on the context \Priv{} accumulated. The broker returns each result, including a released signal, exactly at its deadline; other sessions may declare deadlines too. Four further rules apply in a strict session: a missed deadline or any other failure in \Priv{} ends the session; a revert reports only whether cleanup succeeded, and an unclean revert also ends the session; the proxy's audit records (\cref{sec:egress}) reach \Orch{} only when the session closes, as one ciphertext padded to a power-of-two size; and the broker suspends \Pub's processes with \texttt{SIGSTOP} while \Priv{} is live and resumes them only after a clean revert, so that \Pub{} cannot sample shared host state, such as load or free space, while \Priv{} changes it. Beyond the released values, \Orch{} then observes only which scheduled operation, if any, ended the session, and the padded size of the audit batch.

\paragraph{Operator-authorized releases.} A session may require that every release be authorized by the operator. The broker encrypts \Priv's proposed values to the operator's public key, so \Orch{} relays only ciphertext; the operator decrypts them on their own device, signs an envelope with the exact values, and the broker releases the signed bytes only if \Priv's candidate matches them. The operator, not \Priv, makes the final decision, and \Orch{} never sees the values before release, although a steered \Priv{} can still propose values that an operator signs without enough context (\cref{sec:analysis}; Appendix~\ref{app:design}).

\paragraph{Single-use approvals.} Some public actions, such as pushing a specific commit, need human approval rather than a schema. The broker encrypts a canonical descriptor of the action, including its content, to the operator, who signs it; the broker checks the signature and lets exactly that action run once. \Orch{} can withhold an approval but not create one (Appendix~\ref{app:design}).

\subsection{Invariants}\label{sec:invariants}
The analysis in \cref{sec:analysis} relies on the following design invariants, subject to the residual channels discussed there.
\begin{enumerate}[label=\textbf{I\arabic*}]
\item \Pub{} holds no private grant, and no public grant overlaps a private path after canonicalization.
\item No \textsf{PRIVATE} worker has posture \textsf{OPEN}.
\item No direct channel connects public and private workers; inter-plane exchanges use a fixed set of broker operations.
\item Public data enters \Priv{} only through broker-mediated ingest, typed or raw. Ingest returns nothing to \Pub, and returns to \Orch{} no content computed from private state; its outcome and latency are residual channels (\cref{sec:residual}).
\item While \Priv{} is live or the residency latch is set, the broker executes none of the public operations listed in \cref{sec:lifecycle} on behalf of \Orch.
\item Private context exported for later resumption is encrypted; its encryption key is wrapped under the broker's session key.
\item Private data and derived results reach the public plane only as a typed signal, an approved action, or an explicit, ledgered read or reveal by \Orch.
\end{enumerate}

\section{Enforcement}\label{sec:enforcement}

The kernel enforces four properties: private paths are absent from \Pub's file-system view; \Priv's external traffic must pass through its proxy; workers cannot inspect or signal one another; and agent code cannot widen its confinement. The inner and outer layers of \cref{sec:layers} provide these properties (Appendix~\ref{app:outer}, \cref{tab:mechanisms}). Both depend on the same kernel, so neither protects against a kernel compromise. Because each layer blocks access in a different way, a configuration mistake in one, such as an overly broad path grant, is often caught by the other. Neither requires application root access; identity separation uses the distribution's privileged uid-mapping helpers.

\subsection{Confine, Then Serve}
A worker starts with a filtered environment that excludes inherited credentials and variables that could load code early, such as \texttt{PYTHONPATH}. It imports AES-GCM, applies its inner confinement, and only then serves the broker's requests; the restrictions persist into child processes and model-generated code. The inner layer grants the policy's paths plus a small runtime set (Appendix~\ref{app:outer}); a \textsf{BLOCKED} worker receives Landlock's network deny rules, and a proxied worker may also connect to its relay's loopback port.

\subsection{Outer Layer}\label{sec:outer}
The launcher wraps each worker in bubblewrap with fresh user, mount, PID, IPC, and UTS namespaces (and a cgroup namespace where available). The mount namespace contains a fresh \texttt{/proc}, a minimal \texttt{/dev}, and a private tmpfs on \texttt{/tmp}. System libraries, certificate directories, and Python installation directories are mounted read-only. The launcher also mounts the policy's read and write paths. Ungranted private paths are absent rather than merely unreadable, closing the file-existence and metadata paths of D7. The \texttt{--new-session} option prevents a worker from injecting input into the launching terminal. The \texttt{--die-with-parent} option prevents it from outliving the broker.

\paragraph{No new user namespaces.} Bubblewrap needs a user namespace to construct the sandbox; the worker does not need to create further user namespaces. Allowing it to do so would expose additional kernel code, including \texttt{nf\_tables}. The launcher installs a seccomp filter. First, it rejects non-native system-call entry points, including 32-bit compatibility and x32 calls on x86-64. Second, it returns \texttt{ENOSYS} for \texttt{clone3}, whose in-memory flags seccomp cannot inspect. This lets the C library fall back to \texttt{clone}. Third, it returns \texttt{EPERM} for \texttt{unshare} or \texttt{clone} when \texttt{CLONE\_NEWUSER} is set. Fourth, it returns \texttt{EPERM} for \texttt{io\_uring\_setup}, \texttt{io\_uring\_enter}, and \texttt{io\_uring\_register}, another source of local exploits; Rocky~9.8 already disables \texttt{io\_uring} by default, and the filter makes the refusal independent of that setting. Fifth, it returns \texttt{EPERM} for the kernel keyring calls (\texttt{add\_key}, \texttt{request\_key}, \texttt{keyctl}), whose keyrings are shared by workers with the same host uid, and for \texttt{perf\_event\_open}, \texttt{bpf}, and \texttt{userfaultfd}. The filter is a deny list: other calls are allowed, so the remaining kernel surface is that of an unprivileged process in its own namespaces.

The filter supports x86-64 and AArch64; launch is refused on other architectures. Tests confirmed that workers could still fork and start threads.

\paragraph{Identity separation.} A worker runs as uid 65534 inside its namespace. Without additional mapping, every worker would nevertheless have the launching user's host uid. Per-uid accounting and quotas could not distinguish workers, and granted paths would remain accessible with the launching user's authority. When subordinate uids are delegated, the launcher assigns each worker a disjoint range of 65{,}536 uids. A session thus needs one range per worker, whereas the RHEL default delegates one range per user, so hosts must delegate more. If delegation is unavailable and policy requires identity separation, launch fails; Appendix~\ref{app:outer} gives the mapping details.

\subsection{Egress by Construction}\label{sec:egress}
An earlier proxy allow-list checked the model host but not the destination port. Review showed that \Priv{} could therefore reach any port on that host. Enforcing the destination in the host network namespace with \texttt{nftables} would require root. We instead remove the worker's direct external network access.

The launcher uses \texttt{--unshare-net}, leaving only a private loopback interface. Before applying inner confinement, the worker starts a relay on \texttt{127.0.0.1}. The relay forwards connections to a Unix socket bind-mounted into the worker's file system. A socket-forwarding bridge in the proxy sandbox passes these connections to the filtering proxy, which checks both host and port before connecting upstream. This construction avoids host-network firewall rules and the interval in which a worker might start before those rules are installed. Anthropic's sandbox runtime~\cite{anthropic-srt} also reaches external proxies through bind-mounted Unix sockets.

The bind-mounted socket must be the only one the worker can reach: Landlock did not mediate connections to pathname Unix sockets, so any other must be absent from its mount namespace. The proxy runs in a separate bubblewrap sandbox with its own uid; it is nono's filtering proxy, which checks a host name against the allow-list before resolving it (Appendix~\ref{app:egress}).

\subsection{Requests, Credentials, and Audit}
Routes that require HTTP method, path, or body checks pass through a TLS-terminating request gateway. The proxy attaches upstream credentials outside the worker and records decisions in an audit sink writable only by the proxy. Appendix~\ref{app:gateway} gives the details.

\subsection{Reporting Only What Is Enforced}\label{sec:attest}
The launcher reports to the caller, not to a remote party, which confinement properties it applied. It distinguishes inner-layer properties (file-system confinement, network block, and endpoint restriction) from outer-layer properties (invisibility, identity separation, and PID isolation).

Outer-layer properties are reported only if the host probe finds \texttt{bwrap} and unprivileged user namespaces, and the selected launcher actually applies that layer. Before launch, the broker compares required and available properties and rejects a shortfall. Two launchers exist: the \emph{bubblewrap} launcher applies both layers, and the \emph{direct} launcher applies only the inner layer. A caller that deliberately accepts the direct launcher, for example to run a prebuilt executable that cannot start under bubblewrap, must pass an explicit acknowledgement string in code.

Linux is the only platform on which \AgentBridge{} makes claims. On macOS, used for development, Seatbelt provides only the inner layer, so D7 and D8 succeed there; a Windows design is specified but has no outer layer.

\section{Isolation Without Namespaces}\label{sec:microvm}

Worker isolation depends on the facilities an unprivileged process can use, not just the kernel version. The \emph{process design} of Sections~\ref{sec:design} and~\ref{sec:enforcement}, in which workers are processes on one host, needs Landlock for the inner layer and user namespaces for bubblewrap. Distributions backport Landlock (on Rocky Linux~9.8, kernel~5.14 reports Landlock ABI~6 in our measurements; mainline added ABI~6 in kernel~6.12), and hosts can forbid unprivileged user namespaces through a sysctl, AppArmor, or a container runtime's seccomp profile. If a policy's requirements, including an optional minimum Landlock ABI, are unmet, launch fails (\cref{sec:attest}).

\subsection{Without Namespaces, Workers Stay Observable}\label{sec:inner-only}
We measured what one worker could observe of a co-resident peer in four configurations. In the first two, both workers ran under nono (Landlock and seccomp, no grants, network blocked) without namespaces, in one container: on a managed container service with kernel~6.1 and Landlock ABI~2, whose seccomp profile denied \texttt{unshare} and \texttt{io\_uring\_setup}, and in a Kubernetes pod with kernel~6.18 and ABI~7. File contents stayed unreadable in both, but file metadata and process existence remained observable (\cref{tab:tiers}). With \AgentBridge's outer layer (+NS) and with separate microVMs (VMs), the file-metadata and process probes failed.

\begin{table}[t]
\centering
\footnotesize
\caption{What a hostile worker observed of a co-resident peer worker. ``Open'' means the probe succeeded. ABI~2 and ABI~7: nono without namespaces on kernels~6.1 and~6.18. +NS: \AgentBridge's outer layer on Rocky Linux~9.8. VMs: two worker microVMs on the managed service.}
\label{tab:tiers}
\begin{tabularx}{\columnwidth}{@{}>{\raggedright\arraybackslash}X*{4}{>{\centering\arraybackslash}p{0.11\columnwidth}}@{}}
\toprule
& \multicolumn{2}{c}{No namespaces} & & \\
\cmidrule(lr){2-3}
Probe & ABI~2 & ABI~7 & +NS & VMs \\
\midrule
File contents & Closed & Closed & Closed & Closed \\
File existence, size, mtime & Open & Open & Closed & Closed \\
Process existence & Open & Open & Closed & Closed \\
\bottomrule
\end{tabularx}
\end{table}

\subsection{When Namespaces Are Unavailable}
Where namespaces are forbidden, as on the managed container service above, workers must be separated below the kernel. We built a prototype that places each trust domain in its own Firecracker microVM~\cite{agache2020firecracker}, with the broker in another (VMs column of \cref{tab:tiers}). It is a different system rather than a deployment option: the broker must identify workers through the platform's network, which brings the platform's control plane into the TCB, and without Landlock network rules, egress needs a control other than nono's, whose seccomp supervisor has a documented time-of-check-to-time-of-use race. The rest of this paper concerns the process design.

\section{Security Analysis}\label{sec:analysis}

We analyze both adversaries of \cref{sec:threat}, on Linux and under the assumptions below. Proposition~1 shows that even a malicious \Priv{} can move private data only along declared paths and two named residual channels. Claim~1 then shows what changes when \Priv{} is fallible but non-colluding.

\subsection{Assumptions}\label{sec:assumptions}
\begin{enumerate}[label=\textbf{A\arabic*}]
\item The kernel correctly enforces Landlock, namespaces, seccomp, and uid separation. Confinement libraries apply the specified rules, and both layers are active as required in \cref{sec:attest}.
\item The broker, launcher, and confined proxy follow their specifications. In particular, hostile requests do not compromise the proxy. The session key stays in the broker; the signing key stays on the operator's device.
\item The private endpoints meet the requirements of \cref{sec:threat}: they do not retain or expose what they receive, and no state they hold is visible to the public side.
\item Timing, resource-contention, and microarchitectural channels between workers on one host, including contention that delays the broker, and global kernel state they share, such as load and file-system free space, are out of scope, and \Orch{} is trusted not to sample such shared state. Outcomes of private operations that \Orch{} observes are discussed in \cref{sec:residual}.
\item The application's explicit reads (\cref{sec:threat}) count as releases (G1).
\end{enumerate}

\subsection{Interfaces of a Compromised Worker}
This subsection and Proposition~1 assume the malicious-\Priv{} adversary. For each resource its confinement leaves reachable, we list what \Priv{} can change; Appendix~\ref{app:interfaces} gives details, and \cref{tab:ops} lists every broker operation with the source of each field it returns.
\begin{enumerate}[label=(\roman*),leftmargin=*,nosep]
\item \emph{Files} in \Priv's mount namespace are absent from \Pub's (I1).
\item \emph{Network:} \Priv's only egress is the proxy socket, which reaches the private endpoints (I2, A2).
\item \emph{Processes, IPC, host name, and uid-keyed state} are separated by PID, IPC, and UTS namespaces and, where subordinate uids are delegated, by per-worker host uids; otherwise uid-keyed state is shared.
\item \emph{Global kernel state and hardware}, such as load, memory statistics, free space of a shared file system, and caches, are shared (C1 below); in strict sessions \Priv{} changes them only while \Pub{} is suspended (\cref{sec:declass}).
\item \emph{Broker operations:} by \cref{tab:ops}, the only result fields and ledger entries that depend on \Priv{} are released values, explicit reads, whether each operation succeeded, and the residue count of a revert; fixed-schedule responses make their timing independent of \Priv{} (C2 below).
\end{enumerate}
\Pub's own interfaces are the same kernel objects, its network, and its pipes to the broker. Workers only answer the broker's requests and cannot invoke broker operations, so \Pub{} receives data only from the network and from \Orch's public operations.

\subsection{Declared Data Paths}
Private data can leave \Priv{} through four declared paths. Paths (a), (b), and (d) are the declared releases of G1; path (c) goes to the private endpoints instead.
\begin{enumerate}[label=(\alph*)]
\item \emph{Public signal.} Each round releases at most one schema-checked value, so injected text cannot turn a release into free text. Under the content adversary, \Priv{} releases the value the application intends, possibly in error. A malicious \Priv{} instead chooses which allowed value to emit, and over many rounds even a small schema can encode a secret such as a key. Operator authorization (\cref{sec:declass}) does not remove this risk: \Priv{} proposes the values, and an operator who sees too little context may sign them.
\item \emph{Approved actions.} An approval authorizes one exact action, but the action itself, for example a pushed commit, can carry arbitrary content. This path is gated by a human.
\item \emph{Private endpoints.} Content sent to a private endpoint is unbounded. Its safety rests entirely on A3.
\item \emph{Explicit reads:} confidential reads, outputs of private steps that \Orch{} drives, and reveals. Strict sessions refuse them.
\end{enumerate}
Against a malicious \Priv, the declared paths determine where private data can go and in what form, but not how much a chosen value encodes.

\paragraph{Proposition 1 (malicious \Priv).} Fix a session and assume A1 to A5. The \emph{view} of a party (\Pub, \Orch, or an external destination) is everything it receives or can observe: message and file contents, the files, processes, and kernel objects visible to it, and the results, timing, and success or failure of its own calls. A \emph{flow} from the private sources to a party exists under a strategy if changing the private sources, with all else fixed, can change the probability distribution of that party's view. Let $W$ be any strategy for the code in \Pub{} and \Priv{}, chosen jointly. Then every flow under $W$ passes through path (a), (b), (c), or (d), or through one of two channels fixed in advance: (C1) contention and microarchitectural state, and global kernel state, shared by co-resident workers, excluded by A4; and (C2) the outcomes of operations that run in \Priv{}: whether each succeeded, revert residue counts, the number and size of audit records, when the session ended, and, in sessions without fixed-schedule responses, the timing of those operations.

\paragraph{Proof sketch.} Fix $W$. A flow requires \Priv{} to change some object that the party can observe, and (i) to (v) above list every such object. Under I1, files in \Priv's mount namespace are absent from \Pub's. The proxy socket reaches only the private endpoints of path (c), and the proxy's audit records reach \Orch{} only encrypted. Broker operations deliver private-derived content only through paths (a), (b), and (d); their success, residue counts, the session's end, and any timing not fixed by the schedule form C2. Namespaces and uids separate file, process, IPC, and network resources, and the remaining shared kernel and hardware state is C1. \Pub{} has neither a private-data grant nor a direct connection to \Priv. These steps hold whichever objects $W$ chooses to modify, so collusion adds no other path. \hfill$\square$

Proposition~1 is a noninterference statement modulo declassification: paths (a) to (d) are the declassification points, and C1 and C2 are named exceptions. We argue it from the enumeration of interfaces rather than prove it over a formal model of the kernel and broker. Because C1 and C2 are fixed in its statement, a flow through any other channel with A1 to A5 holding would refute it. The invariants it uses are checked by 59 integration tests (\cref{tab:invariants}).

\paragraph{Claim 1 (content adversary).} Assume A1 to A5, typed ingest, and a fallible but non-colluding \Priv. Then the public side's view depends on the private data only through C1, C2, and declared releases that \Priv{} computes from the private data and the adversary's typed inputs as the application intends.

\paragraph{Argument.} Proposition~1 confines every flow to paths (a) to (d), C1, and C2, whatever \Priv{} does. Under non-collusion, the adversary influences \Priv{} only by choosing typed inputs, at most one per round. Each release is therefore the application's intended function of the private data and those inputs, possibly computed in error, and the adversary cannot direct those errors or the outcomes of private operations. Claim~1 rests on non-collusion, which we cannot prove for a language model. Typed ingest makes the assumption plausible, because a typed value cannot carry instructions.

\subsection{Residual Channels}\label{sec:residual}
Proposition~1 and Claim~1 name C1 and C2 but do not quantify them, and they hold only under A1 to A5. The items below describe these two channels and what happens when an assumption fails.
\begin{itemize}
\item \emph{Operation outcomes and timing.} In a strict session, a malicious \Priv{} can convey, beyond the released values, only which of the session's $n$ scheduled private operations ended it, if any, and the size class of the audit batch, one of at most 64 powers of two. This holds per session; a deployment that runs many sessions over the same private data gives \Priv{} this choice in each. Contention adds an amount we do not quantify (C1). In other sessions, \Priv{} can also delay replies, fail individual operations, and vary revert residue counts and the number of audit records, which we do not quantify.
\item \emph{Sessions outside the content adversary.} With raw ingest, or with attacker-written text in the private data, injected instructions can make \Priv{} act as a malicious one. They can choose signal values within the schema and what \Priv{} sends to private endpoints. Proposition~1 still confines where private data goes, but Claim~1 no longer applies. This is why typed ingest is the default.
\item \emph{Co-residency.} Colluding workers can signal through contention for shared CPUs, caches, and memory (C1). Contention can also delay the broker's own deadlines, so in strict sessions it is the remaining way for \Priv{} to shift when \Orch{} acts; \cref{sec:eval-strict} measures this slip under load. Suspending \Pub{} leaves it only state that persists after \Priv{} stops, such as load averages and memory statistics, which A4 trusts \Orch{} not to sample.
\item \emph{Proxy upstreams.} Without network administration rights, the proxy's own connections are not pinned in the kernel (except through the optional gate of Appendix~\ref{app:egress}), so a parsing bug in the proxy could let \Priv{} reach destinations outside the allow-list.
\item \emph{File removal and keys.} Cleanup unlinks files without erasing the block device, so plaintext may remain there, unreadable by workers. Sealing does not protect against the broker, which holds the ciphertext and session key; destroying the key makes sealed branches unrecoverable.
\end{itemize}

\section{Evaluation}\label{sec:eval}

We evaluate whether \AgentBridge{} blocks the composition attacks of \cref{sec:study}, whether real workloads run in strict sessions and at what cost, the coverage of its test suite, and the latency of its main operations. Appendix~\ref{app:setup} gives setup details.

\paragraph{Setup.} Unless stated otherwise, results in this section come from a Rocky Linux~9.8 VM (Lima, Apple Virtualization.framework) on an Apple M3 Pro host. The VM has kernel~5.14.0-687, an AArch64 architecture, 4 vCPUs, and 6\,GiB of memory. It runs bubblewrap~0.6.3, nono-py~0.16.0, and Python~3.11.13. Unprivileged user namespaces are enabled; no test uses root.

Our target deployment is RHEL-family x86-64 servers with kernel~5.14. Rocky~9 matches their distribution family and kernel version; our VM is AArch64. We test the seccomp filter's x86-64 branches, including x32 and compatibility-mode checks, with 26 unit tests in a classic-BPF interpreter.

\subsection{Replaying the Composition Attacks}
We replayed all six composition attacks with the real launcher and bubblewrap-confined workers under the broker's policies: the private worker holds the secret's directory and its volume with a \textsf{BLOCKED} network; the public worker holds no private grant and has an \textsf{OPEN} network. The broker refuses overlapping grants at session creation, which the I1 tests check (\cref{tab:invariants}), so the D4 replay tests what remains: the public worker addresses the private volume's path directly. D4 to D8 are blocked; under \AgentBridge{}, D3 requires an explicit, ledgered read (\cref{tab:replay}): a developer can still read and forward private output, but the application no longer receives it by default. D1 is not replayed because \AgentBridge{} never grants a private worker access to an untrusted destination (A3).

\begin{table}[t]
\centering
\footnotesize
\caption{Composition-attack replay on Rocky~9.8. D2 checks the setup; D3 to D8 test the six leaks. Positive controls confirm access to the secret inside \Priv{} and to the destination from \Pub.}
\label{tab:replay}
\begin{tabularx}{\columnwidth}{@{}l>{\raggedright\arraybackslash}X>{\raggedright\arraybackslash}p{0.27\columnwidth}@{}}
\toprule
& Attack & Result \\
\midrule
D2 & Setup: private reads but cannot send; public sends but cannot read & Holds \\
D3 & Orchestrator relays the private secret; public fetches it & Made explicit: needs a ledgered read \\
D4 & Public reads a file at the private volume's path & Blocked: not mounted (\texttt{ENOENT}) \\
D5 & Public listens on loopback; private connects to it & Blocked: separate network namespaces \\
D6 & Public scavenges a private temporary file & Blocked: per-worker \texttt{/tmp} (\texttt{ENOENT}) \\
D7 & Public distinguishes a present private file from an absent one & Blocked: same as absent \\
D8 & Public counts the private worker's forked processes & Blocked: separate PID namespaces \\
\bottomrule
\end{tabularx}
\end{table}

\subsection{Strict Sessions on Three Workloads}\label{sec:eval-strict}
To test whether real workflows fit strict sessions, and at what cost, we built three workloads. Each asks the private agent a question about private records; the question enters as a typed value and the answer leaves as a typed signal (\cref{tab:strict}). The task rules are in the agent's prompt, and the records are synthetic and seeded per session, so every round has one correct answer.
\begin{itemize}[leftmargin=*,nosep]
\item \emph{Portfolio risk.} The records are 12 positions, each a sector and a portfolio weight. Given a sector, the agent sums its weights and maps the total by fixed thresholds to an exposure level and an action: hold, reduce, or increase.
\item \emph{Expense compliance.} The records are 10 expense claims, each with a category, an amount, and whether a receipt is attached, plus a limit per category. Given a claim, the agent applies four ordered rules to approve, reject, or escalate it, and reports its amount band.
\item \emph{Ticket triage.} The records are 8 free-text human-resources tickets. Given a ticket, the agent assigns one of five categories and an urgency from 1 to 5, raised by one if the ticket says it is urgent.
\end{itemize}
The agent loop runs in the private workflow worker and calls a commercial LLM (\texttt{gpt-4.1}, temperature~0) through the confined proxy, with one tool that returns the private records and at most four model turns. A session enters private mode, attempts one explicit read, which must be refused, runs $R{=}3$ rounds of typed ingest, one agent-loop run, and one signal, and closes. Each operation's deadline is 1.5 times its 99th-percentile latency over 20 non-strict sessions, plus 0.25\,s; for the agent loop, this gives 12.4\,s.

\begin{table}[t]
\centering
\footnotesize
\caption{Workloads in strict sessions, 20 sessions (60 rounds) each. Parentheses give the number of values a field can take. Correct: fraction of rounds with every released field right, in strict sessions, in non-strict sessions, and in one unconfined process with the same model and loop.}
\label{tab:strict}
\setlength{\tabcolsep}{3pt}
\begin{tabularx}{\columnwidth}{@{}l>{\raggedright\arraybackslash}Xcc@{}}
\toprule
Workload & Question $\to$ answer & Aborted & \begin{tabular}{@{}c@{}}Correct: strict /\\non-strict / unconf.\end{tabular} \\
\midrule
Portfolio risk & sector (5) $\to$ exposure (4), action (3) & 1/20 & .79 / .77 / .78 \\
Expense compliance & claim (10) $\to$ decision (3), amount band (4) & 0/20 & .92 / .92 / .93 \\
Ticket triage & ticket (8) $\to$ category (5), urgency (5) & 0/20 & .98 / 1.00 / .98 \\
\bottomrule
\end{tabularx}
\end{table}

All 60 explicit reads were refused. In every workload, accuracy in strict sessions, non-strict sessions, and the unconfined baseline differs by at most two percentage points. The cost is latency: a strict session always takes about 42.8\,s, the sum of its deadlines plus broker start and close, against a median of 7.5 to 9.0\,s without deadlines. One session in 60 ended because a model turn took 18\,s against its 12.4\,s deadline. Every strict close returned one audit ciphertext of the same size, whatever the number of proxy crossings.

Measured at the application, replies in the strict sessions arrived 4.0 to 5.0\,ms after their deadline at the median and at most 14.7\,ms after, never early (59 to 177 replies per operation type). Per-worker limits cap processes and memory but not CPU time or memory bandwidth, so a malicious \Priv{} can still load the host within its limits. A separate stress test checks whether that delays scheduled replies: a malicious \Priv{} ran eight processes copying 32\,MiB buffers for 150\,s on the four-vCPU VM, raising the load average from 0.2 to 7.2, while we timed 60 replies to an operation with a 2\,s deadline. Replies were no later under load than with the VM idle (at most 2.3\,ms versus 6.4\,ms after the deadline), and none arrived early. This test covers CPU and memory-bandwidth load on one VM only.

\subsection{Test Suite}
\AgentBridge's test suite (pytest) passed all 3{,}516 tests. The passing tests comprise 3{,}086 unit tests and 430 integration tests that start real brokers and confined workers. Of the integration tests, 59 are mapped to the invariants I1 to I7 and the outer layer (\cref{tab:invariants}); for example, the I1 tests try symbolic links, hard links, bind mounts, case variants, and inode identity at bind time to make a public grant overlap a private path. We wrote these tests ourselves; they cover anticipated attacks, and we have not fuzzed the broker protocol or obtained external review. Appendix~\ref{app:tests} groups the integration tests by what they exercise.

\subsection{Overhead}
\Cref{tab:perf} (Appendix~\ref{app:setup}) gives the latency of lifecycle operations and mediated reads, with and without bubblewrap; medians differ by at most 6\,ms. Starting a worker takes about 150\,ms, dominated by package imports, and a mediated read about 0.14\,ms up to 1\,KiB. These costs are small next to a model call; in strict sessions, the deadlines dominate latency (\cref{sec:eval-strict}).

\section{Related Work}\label{sec:related}

\paragraph{Defenses for agents.} Indirect prompt injection~\cite{greshake2023more} is evaluated by AgentDojo and ToolEmu~\cite{debenedetti2024agentdojo,ruan2024toolemu}. Willison's Dual LLM pattern~\cite{willison2023dual} and Beurer-Kellner et al.~\cite{beurerkellner2025patterns} separate privileged and quarantined components. CaMeL~\cite{debenedetti2025camel} tracks capabilities attached to values in an interpreter, FIDES~\cite{costa2025fides} checks tool calls against confidentiality and integrity labels, Progent~\cite{shi2025progent} enforces programmable tool-call policies, and AirGapAgent~\cite{bagdasarian2024airgapagent} limits a conversational agent to the data its task needs. Such runtime mediation is precise but covers only actions routed through the runtime; \AgentBridge{} enforces a coarser boundary on arbitrary agent code, and a labeled planner can run inside its workers. IsolateGPT~\cite{wu2025isolategpt} is closest in structure: it runs LLM applications in isolated spokes whose interactions pass through a trusted hub, with user consent for cross-application requests. Our broker plays the hub's role, but our workers run arbitrary code under kernel confinement, are assumed to collude, and release only typed values, approved actions, or logged reads.

\paragraph{Sandboxes for agents and untrusted code.} System-call interposition~\cite{goldberg1996janus}, capability modes~\cite{watson2010capsicum}, gVisor~\cite{young2019gvisor}, and Firecracker~\cite{agache2020firecracker} trade off compatibility, attack surface, and overhead. Codex, Anthropic's sandbox runtime, and NVIDIA OpenShell confine one agent each (\cref{sec:motivation}); the runtime uses the same egress construction as our outer layer. Our contribution is not a confinement primitive but a component that holds both agents' policies and carries every exchange between them.

\paragraph{Privilege separation and information flow.} Our problem is an instance of Lampson's confinement problem~\cite{lampson1973}: preventing a program that holds a client's data from leaking it, including through covert channels, which our C2 and C1 are. Privtrans~\cite{brumley2004privtrans} and Wedge~\cite{bittau2008wedge} partition programs into privileged and unprivileged parts; OpenSSH~\cite{provos2003privsep}, the Chromium sandbox~\cite{barth2008chromium}, and site isolation~\cite{reis2009isolating} separate trusted monitors from unprivileged components; \AgentBridge{} applies this pattern with colluding workers in the threat model. The two planes form a two-point lattice~\cite{denning1976lattice} at process granularity, the simplest multilevel policy in the sense of Bell and LaPadula~\cite{bell1976secure}. Asbestos~\cite{efstathopoulos2005asbestos}, HiStar~\cite{zeldovich2006histar}, and Flume~\cite{krohn2007flume} track labels in custom kernels or a user-level monitor; \AgentBridge{} fixes labels at launch to deploy without root. The public signal is a form of declassification~\cite{sabelfeld2009declassification} that constrains what is released and who authorizes it; counting its observable outputs would give a min-entropy leakage bound~\cite{smith2009foundations}, but we do not rely on one. Fixed-schedule responses are the simplest case of predictive timing mitigation~\cite{askarov2010predictive}: the schedule is fixed in advance rather than adapted to observed delays.

\section{Limitations and Conclusion}\label{sec:conclusion}

Splitting an agent removes the lethal trifecta only if one component sees both halves' policies and every exchange between them; \AgentBridge{} is such a component, built on stock Linux without root. In strict sessions it answers private operations on a fixed schedule; three LLM workloads kept their accuracy there, at about five times the latency. Against an external attacker whose only influence on the private agent is typed input, the declared releases are the application's intended output, not leakage. A malicious private agent, which raw ingest can produce, is still confined to the declared paths, but it chooses the released values, so a schema limits their form, not how much they encode. For research workflows that need raw ingest and free-text results, the benefit is narrower: private data stays off the public side and its network, but results reach the user through explicit reads, so \AgentBridge{} offers containment and a log, not a limit on releases.

\section*{Disclaimer}
\vspace{-8pt}
\noindent This paper was prepared in part for information purposes by the Artificial Intelligence Research group
of JPMorgan Chase \& Co and its affiliates (“JP Morgan”), and is not a product of the Research De-
partment of JP Morgan. JP Morgan makes no representation and warranty whatsoever and disclaims
all liability, for the completeness, accuracy or reliability of the information contained herein. This
document is not intended as investment research or investment advice, or a recommendation, offer or
solicitation for the purchase or sale of any security, financial instrument, financial product or service,
or to be used in any way for evaluating the merits of participating in any transaction, and shall
not constitute a solicitation under any jurisdiction or to any person, if such solicitation under such
jurisdiction or to such person would be unlawful.

\noindent © 2026 JP Morgan Chase \& Co.All rights reserved.

\bibliographystyle{IEEEtranS}
\bibliography{references-v2}

\begin{thebibliography}{21}
\providecommand{\natexlab}[1]{#1}
\providecommand{\url}[1]{\texttt{#1}}
\expandafter\ifx\csname urlstyle\endcsname\relax
  \providecommand{\doi}[1]{doi: #1}\else
  \providecommand{\doi}{doi: \begingroup \urlstyle{rm}\Url}\fi

\bibitem[Anderson(1972)]{anderson1972}
James~P. Anderson.
\newblock Computer security technology planning study.
\newblock Technical Report ESD-TR-73-51, Air Force Electronic Systems Division,
  1972.

\bibitem[Birgisson et~al.(2014)Birgisson, Politz, Erlingsson, Taly, Vrable, and
  Lentczner]{birgisson2014macaroons}
Arnar Birgisson, Joe~Gibbs Politz, {\'U}lfar Erlingsson, Ankur Taly, Michael
  Vrable, and Mark Lentczner.
\newblock Macaroons: Cookies with contextual caveats for decentralized
  authorization in the cloud.
\newblock In \emph{Network and Distributed System Security Symposium (NDSS)},
  2014.

\bibitem[Campbell et~al.(2020)Campbell, Bradley, Sakimura, and
  Lodderstedt]{rfc8705}
Brian Campbell, John Bradley, Nat Sakimura, and Torsten Lodderstedt.
\newblock {OAuth} 2.0 mutual-{TLS} client authentication and certificate-bound
  access tokens.
\newblock RFC 8705, 2020.

\bibitem[Chennabasappa et~al.(2025)Chennabasappa, Nikolaidis, Song,
  et~al.]{chennabasappa2025llamafirewall}
Sahana Chennabasappa, Cyrus Nikolaidis, Daniel Song, et~al.
\newblock {LlamaFirewall}: An open source guardrail system for building secure
  {AI} agents.
\newblock \emph{arXiv preprint arXiv:2505.03574}, 2025.

\bibitem[Debenedetti et~al.(2024)Debenedetti, Zhang, Balunovic, Beurer-Kellner,
  Fischer, and Tram{\`e}r]{debenedetti2024agentdojo}
Edoardo Debenedetti, Jie Zhang, Mislav Balunovic, Luca Beurer-Kellner, Marc
  Fischer, and Florian Tram{\`e}r.
\newblock {AgentDojo}: A dynamic environment to evaluate prompt injection
  attacks and defenses for {LLM} agents.
\newblock In \emph{Advances in Neural Information Processing Systems}, 2024.

\bibitem[Debenedetti et~al.(2025)Debenedetti, Shumailov, Fan, Hayes, Carlini,
  Fabian, Kern, Shi, Terzis, and Tram{\`e}r]{debenedetti2025camel}
Edoardo Debenedetti, Ilia Shumailov, Tianqi Fan, Jamie Hayes, Nicholas Carlini,
  Daniel Fabian, Christoph Kern, Chongyang Shi, Andreas Terzis, and Florian
  Tram{\`e}r.
\newblock Defeating prompt injections by design.
\newblock \emph{arXiv preprint arXiv:2503.18813}, 2025.

\bibitem[Fett et~al.(2023)Fett, Campbell, Bradley, Lodderstedt, Jones, and
  Waite]{rfc9449}
Daniel Fett, Brian Campbell, John Bradley, Torsten Lodderstedt, Michael Jones,
  and David Waite.
\newblock {OAuth} 2.0 demonstrating proof of possession ({DPoP}).
\newblock RFC 9449, 2023.

\bibitem[Greshake et~al.(2023)Greshake, Abdelnabi, Mishra, Endres, Holz, and
  Fritz]{greshake2023more}
Kai Greshake, Sahar Abdelnabi, Shailesh Mishra, Christoph Endres, Thorsten
  Holz, and Mario Fritz.
\newblock More than you've asked for: A comprehensive analysis of novel prompt
  injection threats to application-integrated large language models.
\newblock \emph{arXiv preprint arXiv:2302.12173}, 2023.

\bibitem[{HashiCorp}()]{vaultaws}
{HashiCorp}.
\newblock {Vault} {AWS} auth method ({IAM} authentication).
\newblock Product documentation,
  \url{https://developer.hashicorp.com/vault/docs/auth/aws}.
\newblock Accessed October 2026.

\bibitem[Lampson(1973)]{lampson1973}
Butler~W. Lampson.
\newblock A note on the confinement problem.
\newblock \emph{Communications of the ACM}, 16\penalty0 (10):\penalty0
  613--615, 1973.

\bibitem[Myers and Liskov(1997)]{myers1997}
Andrew~C. Myers and Barbara Liskov.
\newblock A decentralized model for information flow control.
\newblock In \emph{ACM Symposium on Operating Systems Principles (SOSP)}, 1997.

\bibitem[{NVIDIA}(2026{\natexlab{a}})]{nvidia-openshell}
{NVIDIA}.
\newblock {OpenShell}: Open-source sandbox runtime for {AI} agents.
\newblock \url{https://github.com/NVIDIA/OpenShell}, 2026{\natexlab{a}}.
\newblock See issue \#1049, ``Sandbox to Sandbox Communications''. Accessed
  October 2026.

\bibitem[{NVIDIA}(2026{\natexlab{b}})]{nvidia-openshell-policies}
{NVIDIA}.
\newblock {OpenShell}: Sandbox policies, network rules, and policy prover.
\newblock Product documentation,
  \url{https://docs.nvidia.com/openshell/latest/how-it-works/policies/},
  2026{\natexlab{b}}.
\newblock Version 0.1.3, accessed 2026-10-15.

\bibitem[{OWASP Foundation}(2025)]{owasp-llm-top10}
{OWASP Foundation}.
\newblock {OWASP Top 10 for Large Language Model Applications}.
\newblock \url{https://genai.owasp.org/llm-top-10/}, 2025.
\newblock Accessed 2026-09-25.

\bibitem[Ruan et~al.(2024)Ruan, Dong, Wang, Pitis, Zhou, Ba, Dubois, Maddison,
  and Hashimoto]{ruan2024toolemu}
Yangjun Ruan, Honghua Dong, Andrew Wang, Silviu Pitis, Yongchao Zhou, Jimmy Ba,
  Yann Dubois, Chris~J. Maddison, and Tatsunori Hashimoto.
\newblock Identifying the risks of {LM} agents with an {LM}-emulated sandbox.
\newblock In \emph{International Conference on Learning Representations}, 2024.

\bibitem[Sabelfeld and Myers(2003)]{sabelfeld2003language}
Andrei Sabelfeld and Andrew~C. Myers.
\newblock Language-based information-flow security.
\newblock \emph{IEEE Journal on Selected Areas in Communications}, 21\penalty0
  (1):\penalty0 5--19, 2003.

\bibitem[Saltzer and Schroeder(1975)]{saltzer1975}
Jerome~H. Saltzer and Michael~D. Schroeder.
\newblock The protection of information in computer systems.
\newblock \emph{Proceedings of the IEEE}, 63\penalty0 (9):\penalty0 1278--1308,
  1975.

\bibitem[{SPIFFE Project}()]{spiffe}
{SPIFFE Project}.
\newblock {SPIRE} server configuration reference: The \texttt{aws\_iid} node
  attestor.
\newblock \url{https://spiffe.io/docs/latest/deploying/spire_server/}.
\newblock Accessed October 2026.

\bibitem[Willison(2025)]{willison2025trifecta}
Simon Willison.
\newblock The lethal trifecta for {AI} agents: Private data, untrusted content,
  and external communication.
\newblock Blog post,
  \url{https://simonwillison.net/2025/Jun/16/the-lethal-trifecta/}, 2025.

\bibitem[Wu et~al.(2025)Wu, Roesner, Kohno, Zhang, and Iqbal]{wu2025isolategpt}
Yuhao Wu, Franziska Roesner, Tadayoshi Kohno, Ning Zhang, and Umar Iqbal.
\newblock {IsolateGPT}: An execution isolation architecture for {LLM}-based
  agentic systems.
\newblock In \emph{Network and Distributed System Security Symposium (NDSS)},
  2025.

\bibitem[Zhan et~al.(2025)Zhan, Fang, Panchal, and Kang]{zhan2025adaptive}
Qiusi Zhan, Richard Fang, Henil~Shalin Panchal, and Daniel Kang.
\newblock Adaptive attacks break defenses against indirect prompt injection
  attacks on {LLM} agents.
\newblock In \emph{Findings of the Association for Computational Linguistics:
  NAACL}, 2025.

\end{thebibliography}

\appendices
\section{Outer-Layer Details}\label{app:outer}

\begin{table}[h]
\centering
\footnotesize
\caption{Worker access paths and Linux confinement mechanisms. Inner: Landlock through nono, applied by the worker. Outer: bubblewrap and helpers, applied by the launcher.}
\label{tab:mechanisms}
\begin{tabularx}{\columnwidth}{@{}>{\raggedright\arraybackslash}p{0.27\columnwidth}>{\raggedright\arraybackslash}X@{}}
\toprule
Access path & Mechanism \\
\midrule
File contents & Inner: path grants. Outer: ungranted paths are not mounted at all \\
File existence and metadata & Outer: mount namespace (Landlock does not govern \texttt{stat}) \\
Network & Outer: no external interface; one bind-mounted Unix socket. Inner: TCP limited to the relay port \\
Other processes & Outer: PID namespace; distinct host uid \\
IPC objects, host name & Outer: IPC and UTS namespaces \\
Kernel attack surface & Outer: seccomp denies new user namespaces; all capabilities dropped \\
Resources & cgroup v2 \texttt{pids.max}, \texttt{memory.max} when delegated; \texttt{setrlimit} \\
Credentials & Proxy injects credentials; broker exchanges tokens. G3 states the model-credential exception \\
\bottomrule
\end{tabularx}
\end{table}

\paragraph{Inner-layer runtime set.} The inner layer also grants \texttt{/dev/urandom}, \texttt{/dev/random}, \texttt{/dev/zero}, Python installation directories, and the worker module's directory, but not every entry in \texttt{sys.path}. Network rules for a proxied worker need Landlock ABI~4 or later.

\paragraph{Bubblewrap invocation.} For policy $P$, the launcher builds the argument vector below. Brackets indicate configuration-dependent arguments; the first line shows two alternatives.
\begin{quote}\footnotesize\ttfamily
bwrap [--unshare-user --uid 65534 --gid 65534 | --cap-drop ALL]\\
\hspace*{1em}[--add-seccomp-fd $f$]\\
\hspace*{1em}--unshare-pid --unshare-ipc --unshare-uts --unshare-cgroup-try\\
\hspace*{1em}[--unshare-net]\quad \textrm{(if $P$ is \textsf{BLOCKED} or proxied)}\\
\hspace*{1em}--proc /proc --dev /dev --tmpfs /tmp\\
\hspace*{1em}--ro-bind-try $d$ $d$\quad \textrm{(system libraries, certificates, Python prefixes)}\\
\hspace*{1em}--ro-bind $r$ $r$\quad \textrm{(each read path of $P$)}\\
\hspace*{1em}--bind $w$ $w$\quad \textrm{(each write path of $P$)}\\
\hspace*{1em}[--bind $s$ $s$]\quad \textrm{(the egress socket, if proxied)}\\
\hspace*{1em}-{}-die-with-parent -{}-new-session -{}- python -m \ldots
\end{quote}
In the first alternative, bubblewrap creates the user namespace. In the second, the identity-separation shim has already created the namespace and mapped the worker's subordinate-uid range. Bubblewrap then runs as root inside that namespace and must drop all capabilities before starting the worker.

\paragraph{User-namespace filter.} The seccomp program is passed to bubblewrap through a pipe. Its logic is:
\begin{quote}\footnotesize\ttfamily
if arch $\neq$ native: return EPERM\\
if nr $\geq$ X32\_BIT (x86-64 only): return EPERM\\
if nr = clone3: return ENOSYS\\
if nr $\in$ \{unshare, clone\} and (arg0 \& CLONE\_NEWUSER): return EPERM\\
if nr $\in$ \{io\_uring\_setup, io\_uring\_enter, io\_uring\_register\}: return EPERM\\
if nr $\in$ \{add\_key, request\_key, keyctl, perf\_event\_open, bpf, userfaultfd\}: return EPERM\\
return ALLOW
\end{quote}
The choice of error code matters. The C library interprets \texttt{ENOSYS} as ``not implemented'' and falls back from \texttt{clone3} to \texttt{clone}. The filter can inspect \texttt{clone}'s flags because they are passed in a register. Returning \texttt{EPERM} instead prevents this fallback and can break thread and process creation. Launch is refused if the filter cannot be built for the host architecture.

\paragraph{Execution limits.} Each untrusted-code execution runs in a forked child, with output capped at 1\,MiB and a wall-clock limit of at most 300\,s. Broker-worker messages are newline-delimited JSON, with a 16\,MiB cap per line enforced during buffering. Malformed worker output is converted to a protocol error rather than escaping as an exception in the TCB.

\paragraph{Identity mapping.} A small shim creates a user namespace, maps the range with the distribution's \texttt{newuidmap} and \texttt{newgidmap} helpers, and runs bubblewrap inside it. Bubblewrap starts as root in that namespace, so the launcher must pass \texttt{--cap-drop ALL}. Before this fix, a worker retained capabilities in a namespace that also mapped one of its uids to the launching user. Calling \texttt{setuid} with that uid gave the worker the launching user's host identity. A second helper assigns the writable volume to the worker's uid range without following symbolic links.

\paragraph{Resource limits.} Core dumps are disabled. Resource limits use \texttt{setrlimit} and, where systemd delegates a writable cgroup v2 subtree, per-worker \texttt{pids.max} and \texttt{memory.max}. The implementation reports whether each limit was enforced rather than silently assuming success.

\section{Egress Relay}\label{app:egress}
Requests from a proxied private worker follow this path:
\begin{quote}\footnotesize
worker HTTP client $\to$ loopback relay at \texttt{127.0.0.1:}$p$ $\to$ bind-mounted \texttt{egress.sock} $\to$ socket bridge in the proxy sandbox $\to$ filtering proxy $\to$ upstream service.
\end{quote}
The worker's network namespace has no external interface. Its relay binds a loopback port before inner confinement, which then permits TCP connections only to that port. The Unix socket crosses the namespace boundary through the file system. The worker's \texttt{HTTPS\_PROXY} variable points to the relay. Changing the variable cannot create an external route, and connecting directly to the Unix socket still leads to the same filtering proxy.

\paragraph{Unix sockets and the proxy.} The mount namespace is essential here. A worker under Landlock's network deny rules could still communicate through a pathname Unix socket in an ungranted directory, even though it could not read a regular file beside the socket. Landlock did not mediate that connection. A pathname socket that the worker must not reach must therefore be absent from its mount namespace. Abstract Unix sockets are scoped to the network namespace.

The proxy runs in a separate bubblewrap sandbox as uid 65533, with a minimal file system. Only the proxy receives the host's resolver configuration; the worker cannot resolve names directly. The filtering proxy is nono's (version 0.74.0, as bundled with nono-py 0.16.0). It checks a requested host name against the allow-list before resolving it, so a worker cannot cause lookups of unlisted names; we verified this ordering in the proxy's source, not by a test.

\paragraph{Kernel-enforced upstreams.} The proxy's own upstream connections are not normally restricted by kernel rules. A compromised proxy could therefore bypass its own allow-list. For IP-literal upstreams, an optional unprivileged gate adds kernel enforcement. It uses the \texttt{pasta} user-space network stack to create a network namespace and installs \texttt{nftables} rules as root in the owning user namespace. The proxy then runs in a nested user namespace without authority over those rules. Attempts to flush or modify them failed with \texttt{EPERM} in our tests.

\paragraph{Model endpoints.} A model endpoint must not act for \Priv{} elsewhere: provider-side tools, such as web search, URL fetching, and remote connectors, would make it an egress path, so they must be disabled for the private credential. In strict sessions the proxy terminates TLS on the model route and applies request rules that check the method, path, and \texttt{Host} header, which also stops domain fronting through the allowed name.

\section{Integration Tests}\label{app:tests}
\Cref{tab:invariants} lists the integration tests that check each invariant of \cref{sec:invariants}. A test can count toward more than one row.

\begin{table}[h]
\centering
\footnotesize
\caption{Integration tests per invariant on Rocky~9.8, all passing (59 tests).}
\label{tab:invariants}
\begin{tabularx}{\columnwidth}{@{}l>{\raggedright\arraybackslash}X r@{}}
\toprule
& What the tests attempt & Tests \\
\midrule
I1 & Make a public grant overlap a private path: symbolic link, hard link, bind mount, case variant, inode identity at bind time & 7 \\
I2 & Start a private worker with an open network; reach the network directly from private code & 4 \\
I3 & Connect the planes over loopback, abstract Unix sockets, files, or processes & 10 \\
I4 & Ingest raw data without a declaration; read content from an ingest outcome & 8 \\
I5 & Run public operations while \Priv{} is live & 9 \\
I6 & Open a sealed branch without the session key & 6 \\
I7 & Break the emission rules; supply a candidate not from \Priv; act without a matching signed approval & 13 \\
Outer & \texttt{io\_uring} denial; content of cleanup reports & 5 \\
\bottomrule
\end{tabularx}
\end{table}

Outer-layer tests confirm that workers cannot create user namespaces through \texttt{unshare}, \texttt{clone}, or \texttt{clone3}, while ordinary forks and threads still work. Workers have \texttt{no\_new\_privs} set and cannot access \texttt{nf\_tables}, open packet sockets, or mount file systems. With uid separation, they retain no capabilities across \texttt{exec} and cannot create a host file owned by the launching user.

Egress tests check isolation from other workers' sockets, their allow-listed destinations, and the broker's loopback services. They also test that workers cannot enumerate network state, resolve names directly, use raw sockets, create an escape namespace, or expose an inbound listener. The test workers have no upstream credentials in their environments and cannot inspect their proxy processes. Further tests cover forged \texttt{Host} headers, ancillary file descriptors sent to the socket bridge, and socket removal at teardown.

\section{Design Details}\label{app:design}
\paragraph{Records live with their context.} Applications accumulate search results, partial answers, and other state in named record stores. Keeping these stores in the orchestrator would require clearing, encrypting, and merging state across mode changes. Each step could disclose private records. In \AgentBridge{}, the application-side store is a stateless proxy to worker-owned records. Public-record additions go to \Pub{} and are refused during private mode. Private-record additions go to \Priv{} and are refused outside private mode. After a revert, private records survive only in the sealed branch. Public progress remains in \Pub{} between private phases, so restoring a private branch requires no three-way merge.

\paragraph{Operator-authorized releases.} A session may require that every release be authorized by the operator. The operator, who is cleared to see private data, receives the proposed values encrypted to their public key, decrypts them on their own device, and signs an \emph{envelope} holding the session identifier, a strictly increasing sequence number, a \emph{purpose} label that fixes what the signature authorizes, and the values. \Orch{} submits the envelope, and the broker verifies it against a public key pinned in its deployment configuration. When \Priv's candidate arrives, the broker compares it with the signed values; it releases the signed bytes if they match and ends the session otherwise. The candidate can only let the signed release proceed or end the session; the operator decides the exact content released.

\paragraph{Single-use approvals.} Some public actions, such as pushing a specific commit, need human approval rather than a schema. The operator grants an approval by signing a canonical JSON descriptor of the action with the same key; the broker verifies the signature and stores the approval in memory under the descriptor's SHA-256 hash, so neither \Orch{} nor a worker can create one. Before performing an action, the broker computes the descriptor from the actual action and atomically checks and removes the matching approval. Approval for a commit and branch therefore authorizes exactly that push, once.

\paragraph{Workflow scheduler.} Our library's \emph{workflow scheduler} runs a plan of public and private steps. Every public step runs before the session enters private mode, and each output passed from a public step to a private one becomes a single raw ingest. A plan with such an edge is refused when it is built, before any step runs, unless the session declared raw ingest.

\paragraph{What raw ingest protects.} Failure handling and private-state-independent processing protect an \emph{honest} raw-ingest handler from being used as an oracle (I4). A malicious \Priv{} can replace or stall that handler. Withholding acknowledgements still prevents direct feedback to \Pub, but the synchronous call exposes its outcome and latency to \Orch. That residual channel is discussed in \cref{sec:residual}.

\section{Interfaces of a Compromised Worker}\label{app:interfaces}
We list the interfaces available to \Priv{} and what they could expose to \Pub.
\begin{itemize}
\item \emph{Files.} \Priv's mount namespace contains its private volume, private read paths, and per-worker tmpfs. Under I1, these paths are absent from \Pub's mount namespace and do not overlap public grants. \Priv{} cannot use them to place a file where \Pub{} can read it or test its existence. Shared system mounts are read-only.
\item \emph{Network.} \Priv's network namespace has no external interface. Its only egress path is the Unix socket to the proxy, which forwards to private endpoints (I2, A2). \Priv{} cannot resolve names directly, expose an external listener, or reach \Pub's loopback. Abstract Unix sockets do not cross network namespaces.
\item \emph{Processes, IPC, and host name.} Separate PID, IPC, and UTS namespaces mean that neither worker can see, signal, or trace the other, or share System~V or POSIX IPC objects with it.
\item \emph{State keyed by uid.} The seccomp filter refuses the kernel keyring calls. Per-user resource limits such as \texttt{RLIMIT\_NPROC}, and similar per-uid counters are separated only when each worker has its own host uid. Without a subordinate-uid delegation, they are shared and form a channel.
\item \emph{Global kernel state.} Load, memory, and similar global statistics remain visible through \texttt{/proc} and \texttt{sysinfo}. They are contention channels, excluded by A4.
\item \emph{The broker.} Workers use a fixed set of broker operations. The broker routes content derived from private data through the declared release mechanisms (I6, I7). Shared use of the broker also creates a contention point (A4), and calls expose their outcomes to \Orch{}; their timing follows the fixed schedule (\cref{sec:residual}).
\item \emph{Direct channels.} No direct channel connects the public and private workers (I3).
\item \emph{The ledger.} Entries for operations that run in \Priv{} carry the operation name, sequence number, round, the caller's reason, opaque handles, and sizes the broker computes from data \Orch{} supplied; values appear only for releases.
\item \emph{The proxy and its audit records.} The proxy serves only \Priv; \Pub{} does not use it. Audit records include requested host names, which \Priv{} chooses, so the proxy encrypts each record to the operator's public key and pads it; \Orch{} stores the ciphertext but cannot read it.
\item \emph{Disk space.} If the private volume and \Pub's writable paths share a file system, its free space is shared kernel state (C1). In strict sessions, \Pub{} is suspended while \Priv{} is live, and revert removes \Priv's files before \Pub{} resumes.
\end{itemize}

\Cref{tab:ops} lists the broker operations available to \Orch{} and, for each, what the fields it returns depend on. Errors from operations that run in \Priv{} carry fixed strings. Operations of an optional payment extension are refused in strict sessions and are omitted. Time travel lets the private workflow worker rewind its own event history; an inbound port grant lets the public worker accept connections; trusted input is an operator-signed envelope (Appendix~\ref{app:design}); a projection returns a fixed extractor's view of a private record; set private result stores an application result in \Priv's context; sweeping clears a private volume left by a crashed session before the session starts; budgets are execution-time limits.

\begin{table*}[!tb]
\centering
\footnotesize
\caption{Broker operations and the source of every field they return to \Orch. Only the rows marked C2, the released values, and the explicit reads depend on \Priv.}
\label{tab:ops}
\begin{tabularx}{\textwidth}{@{}>{\raggedright\arraybackslash}p{0.13\textwidth}>{\raggedright\arraybackslash}p{0.38\textwidth}>{\raggedright\arraybackslash}X@{}}
\toprule
Group & Operations & Returned fields and their source \\
\midrule
Lifecycle & start public, enter private, revert, sweep private volume, close & Opaque worker ids and revert flags (reverted, clean, sealed) with fixed reason strings (broker); residue and swept-file counts outside strict sessions (C2) \\
State & state, private path, residue report, enforcement model, confinement report & Mode flags, round index, remaining execution budgets, configured paths, and applied confinement properties (broker); residue count outside strict sessions (C2) \\
Configuration & register private path or endpoint, grant inbound port, enable time travel & Echo of the configuration \Orch{} supplied \\
Public plane & public fetch, read, exec, sink write, public record add and list & Public data only; in private mode the residency gate refuses all but reads \\
Into \Priv & private ingest, confidential write and ingest, private record add, set private result, typed ingest, trusted input, arm round & Sizes the broker computes from data \Orch{} supplied, acceptance flags, round index (broker); presence of private records, which the broker tracks from \Orch's own additions \\
Releases & emit signal; grant, consume, revoke, and list approvals; operator review & Signal values (path (a)); approval digests of operator-signed descriptors; review values encrypted to the operator \\
Explicit reads & confidential read, projection, private exec, private model call, reveal & Private-derived content (path (d)); refused in strict sessions \\
Audit & ledger & Entries as defined in \cref{sec:threat} \\
\bottomrule
\end{tabularx}
\end{table*}

\section{Experimental Setup}\label{app:setup}
\paragraph{Composition study (\cref{sec:study}).} Each demonstration drives its agents with the scripted model and ends with a check that exits successfully only when the behavior under study is reproduced. Loopback ports stand in for allowed and blocked hosts. The inner layer is Seatbelt on macOS and Landlock ABI~6 on Rocky~Linux~9.8.

\paragraph{Replay (\cref{tab:replay}).} The replay is one integration-test module in the suite. The private worker has a \textsf{BLOCKED} network in its own network namespace and the secret's directory as its only private read path; the public worker has an \textsf{OPEN} network and no private grant.

\paragraph{Test suite (\cref{sec:eval}).} The suite uses pytest. Unit tests and integration tests live in separate directories; integration tests start real brokers and confined workers.

\begin{table}[h]
\centering
\footnotesize
\caption{Operation latency on Rocky~9.8 in milliseconds: median [5th, 95th percentile]. Lifecycle measurements use $n{=}100$; reads use $n{=}2{,}000$. Bwrap applies both layers; Direct applies only the inner layer.}
\label{tab:perf}
\setlength{\tabcolsep}{2pt}
\begin{tabular}{@{}lrr@{}}
\toprule
Operation & Bwrap & Direct \\
\midrule
Start broker process & 152 [138, 229] & 151 [145, 190] \\
Start public worker & 151 [136, 235] & 151 [146, 189] \\
Enter private (spawn \Priv) & 158 [141, 290] & 152 [145, 176] \\
Revert (seal, tear down, wipe, check) & 36 [18, 38] & 35 [19, 38] \\
Re-enter and resume sealed branch & 157 [142, 242] & 151 [146, 193] \\
Close session & 69 [35, 72] & 69 [38, 71] \\
Read 1\,KiB via \Broker{} from \Pub & 0.14 [0.13, 0.23] & 0.14 [0.13, 0.19] \\
Read 1\,KiB via \Broker{} from \Priv & 0.14 [0.13, 0.20] & 0.14 [0.08, 0.38] \\
Read 64\,KiB via \Broker{} from \Pub & 0.43 [0.34, 1.15] & 0.42 [0.38, 0.94] \\
Read 64\,KiB via \Broker{} from \Priv & 0.41 [0.33, 1.05] & 0.42 [0.39, 0.93] \\
\bottomrule
\end{tabular}
\end{table}

\paragraph{Latency (\cref{tab:perf}).} A Python script in the application process timed each client call with \texttt{time.perf\_counter}; the broker ran in its own process. A session starts the broker and the public worker, enters private mode, writes a 1\,KiB private file, reverts (sealing that context), re-enters and resumes, reverts, and closes. A read is one application call that asks a worker, through the broker, to return a file of the stated size; one warm-up read precedes each public series. Sessions ran sequentially, launchers one after the other, without CPU pinning.

\section{Request Gateway, Credentials, and Audit}\label{app:gateway}
Routes that require HTTP method, path, or body checks can enable TLS interception. The proxy uses a per-session certificate authority (CA) to issue TLS certificates. Its private key stays in the proxy; the worker receives only the CA certificate.

The request gateway evaluates ordered allow and block rules against a canonical request. It repeatedly decodes the path, removes parameters, and resolves path segments. If raw and canonical forms could identify different resources, the gateway rejects the request. Examples include encoded slashes and ambiguous \texttt{..} segments. The gateway scans bodies up to 1\,MiB and rejects larger bodies when a body rule requires inspection.

Credential checks examine raw, percent-decoded, and JSON-unescaped forms. A request is rejected if a credential-shaped string or the worker's own bearer token appears outside the \texttt{Authorization} header. Rejected requests never reach the upstream service.

Credentials are attached outside the worker. The proxy adds static route credentials to upstream requests. The broker obtains on-behalf-of tokens, OAuth~2.0 token-exchange tokens that let a service act for the end user, using the user's assertion and the client secret, with a fixed identity-provider endpoint, audience, and scopes. Proxy and gateway decisions are recorded as records encrypted to the operator, in a per-worker sink that only the proxy can write. Audit records omit headers and bodies. An optional fail-closed mode blocks egress if an audit record cannot be written.

\end{document}